\documentclass[journal]{IEEEtran}

\usepackage{amsmath,amssymb,amsthm,bm}
\usepackage{upgreek}
\usepackage{balance}
\usepackage{cite}
\usepackage{algorithm}
\usepackage{algpseudocode}
\usepackage[hidelinks]{hyperref}
\usepackage{graphicx}
\usepackage{amsmath,amsfonts}
\usepackage{array}
\usepackage{textcomp}
\usepackage{stfloats}
\usepackage{url}
\usepackage{verbatim}
\usepackage[caption=false,font=footnotesize]{subfig}
\newcommand{\C}{\mathbb C}
\newcommand{\R}{\mathbb R}
\newcommand{\Real}{\operatorname{Re}}
\newcommand{\Imag}{\operatorname{Im}}
\newcommand{\diag}{\operatorname{diag}}

\newcommand{\one}{\mathbf 1}
\newcommand{\zero}{\mathbf 0}
\newcommand{\norm}[1]{\left\lVert#1\right\rVert}

\newtheorem{proposition}{Proposition}

\theoremstyle{remark}

\allowdisplaybreaks[1]
\begin{document}

\title{User-Specific Symbol-Level Precoding Design for MU-MISO Communications with Multi-Level Modulations}

\author{Hongyao Li,~\IEEEmembership{Graduate Student Member,~IEEE},  
Ang Li,~\IEEEmembership{Senior Member,~IEEE}, 

Xiaoyan Hu,~\IEEEmembership{Senior Member,~IEEE},  
and Christos Masouros,~\IEEEmembership{Fellow,~IEEE}%
\thanks{Hongyao Li, Ang Li, and Xiaoyan Hu are with the School of Information and
Communications Engineering, Faculty of Electronic and Information Engineering, Xi’an Jiaotong University, 
Xi’an, Shaanxi 710049, China (e-mail:
hy.li.2026@stu.xjtu.edu.cn; ang.li.2020@xjtu.edu.cn; 
xiaoyanhu@xjtu.edu.cn).

Christos Masouros is with the Department of Electronic and Electrical
Engineering, University College London, WC1E 7JE London, U.K. (e-mail:
c.masouros@ucl.ac.uk).}%
}

\maketitle

\begin{abstract}
Conventional symbol-level precoding (SLP) designed for
quadrature amplitude modulation (QAM) in a multi-antenna communication system aims 
to maximize interference exploitation through a
common scaling factor shared by all
users. 
However, unfavorable channel conditions of one or a few users may limit the maximum value of the common scaling factor, 
thereby degrading the overall
error-rate performance.
To address this limitation, we propose a user-specific SLP
framework for multi-user multiple-input single-output (MU-MISO) downlink systems. The
 proposed design assigns a user-specific
scaling factor to each user, 
and minimizes the average effective noise
variance after receiver scaling under a
transmit power constraint while preserving
the constructive interference (CI) conditions.
We derive the optimal transmit vector and
circumvent the precoding matrix by firstly analyzing the Karush-Kuhn-Tucker (KKT)
conditions of the transmit power minimization subproblem.
The resulting reduced objective is the product
of a quadratic power term and an inverse-square
scaling penalty.
We further transform this problem into a strictly convex problem and obtain a unique global
minimizer, from which the optimal solution of
the original normalized problem can be recovered.
We then develop a direct block coordinate descent (BCD) algorithm with
Newton updates to obtain an approximate solution efficiently,
which updates the CI perturbations in
closed form and refines the user-specific scaling
factors using Newton's method.
Simulation results demonstrate that the proposed
scheme significantly improves the bit error rate
(BER) performance over conventional linear precoding
and existing SLP benchmarks, particularly for
higher-order QAM modulations, achieving a signal-to-noise ratio (SNR) gain as large as
$10$~dB at an error-rate level of $10^{-3}$ for 256QAM.

\end{abstract}


\section{Introduction}

Multiple-input multiple-output (MIMO)
enables the simultaneous transmission of multiple streams
and serves as a key technology for sixth-generation (6G) wireless networks \cite{MIMO1}, \cite{MIMO2}, \cite{MIMO3}.
Its performance, however, is limited by
multi-user interference (MUI) caused by the 
simultaneous transmission of data streams over shared
time-frequency resources \cite{MIMO4}, \cite{MIMO5}, \cite{MIMO7}.
Transmit precoding therefore plays an important
role in managing interference and improving
system performance \cite{MIMO6}.

When the channel state information (CSI) is available at the transmitting side,
dirty paper coding (DPC) achieves the capacity
region of the Gaussian MIMO broadcast channel
by pre-subtracting the MUI \cite{DPC}, while its
implementation complexity limits its practical
application.
As suboptimal approximations to DPC, Tomlinson-Harashima precoding (THP) 
and vector perturbation (VP) precoding are studied in \cite{THP} and \cite{VP1,VP2,VP3}.
Compared with DPC, THP provides
a more practical nonlinear alternative through
successive interference cancellation (SIC) and
modulo operations.
VP precoding further introduces
a lattice perturbation into the data symbols
to reduce the required transmit power \cite{CM1,CM2,CM3}.
The above three nonlinear precoding approaches
incur excessive computational complexity,
motivating the development of lower-complexity
linear precoding schemes.
Among linear precoding techniques, zero-forcing
(ZF) eliminates MUI through
channel inversion \cite{ZF1}, but may cause severe noise amplification effect.
Based on ZF precoding, regularized zero-forcing (RZF)
introduces a regularization term to balance MUI suppression and noise amplification \cite{ZF2}.
Beyond these structured designs, optimization-based precoding methods
have become more popular in recent years, with signal-to-interference-plus-noise
ratio (SINR) balancing \cite{SINR2}
and power minimization (PM) \cite{SINR} serving as two representative formulations.
In particular, SINR balancing maximizes the minimum
user SINR subject
to a transmit power constraint \cite{SINR3,SINR4} while 
PM minimizes
the total transmit power while satisfying
prescribed SINR requirements for all users \cite{PM1}.

The aforementioned precoding methods aim to eliminate or suppress MUI, without
exploiting the known interference signals at the base station (BS) \cite{SLP01}, \cite{SLP02}, \cite{SLP03}.
The pioneering studies that investigate MUI in \cite{slp1} and \cite{slp2} show that interference can be classified into
constructive interference (CI) or destructive interference (DI).
Building on this concept, \cite{slp3} proposes the correlation rotation precoding,
which actively rotates interference to align it with the desired signal,
thereby converting all interference
into constructive gains.
In recent years, the integration of symbol-level precoding (SLP)
with optimization theory has broadened its applications
and further improved the communication performance.
For example, a CI maximum ratio transmission (CI-MRT)
precoding scheme is proposed in \cite{slp4} and \cite{slp5},
improving upon correlation rotation precoding
by avoiding ZF operations.
Studies in \cite{slp5} further investigate PM
and weighted signal-to-noise
ratio (SNR) balancing based on the same CI metric.
Subsequently, the works in \cite{slp6} and \cite{slp7} introduce refined CI metrics
by defining constructive regions for phase-shift keying (PSK)
constellations, within which all interference is constructive.
This formulation relaxes the requirement that interference must
be strictly aligned with the desired symbol,
yielding further performance gains over the strict phase rotation, referred to as
the non-strict phase rotation \cite{LAPSK}.
In \cite{LAQAM}, SLP is further extended to quadrature amplitude 
modulation (QAM) constellations, demonstrating that
even for higher-order QAM where only outer constellation points
are capable of benefiting from CI, 
substantial performance gains can still be achieved
through reduced noise amplification.
More recently, the study in \cite{MMSESLP} proposes a 
novel SLP design that aims to minimize the weighted mean-square
error (MSE) between the received signal and the constellation point
within the CI region.
The work in \cite{SERSLP} directly investigates the
average symbol error rate (SER) minimization problem
for QAM modulations and proposes a double-space alternating optimization
algorithm.

Despite that SLP has been extensively studied and presents 
better performance than traditional precoding methods, one core problem is that the 
performance of SLP for multi-level modulations is still far from 
satisfactory, whose performance is limited by the data 
symbols modulated in the inner constellation points that 
cannot fully exploit CI. In such scenario, 
current SLP approaches would assign a common scaling factor to all users, 
and the maximum value of the common scaling factor would be inferior when unfavorable 
channel conditions are experienced by some users.

\begin{figure}[!t]
    \centering
    \subfloat[Conventional SLP]{%
        \includegraphics[width=3.4in]{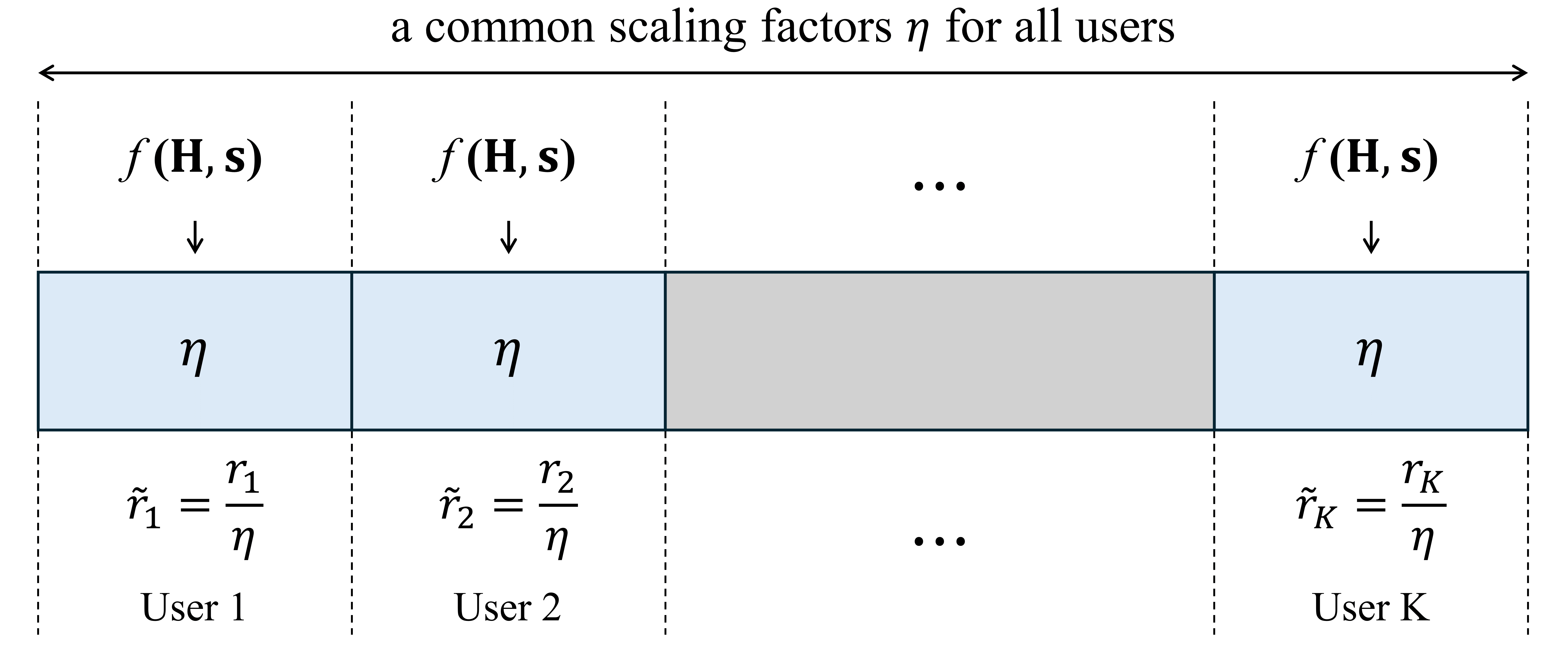}%
        \label{all1}%
    }\\[0pt]%
    \subfloat[Proposed user-specific SLP]{%
        \includegraphics[width=3.4in]{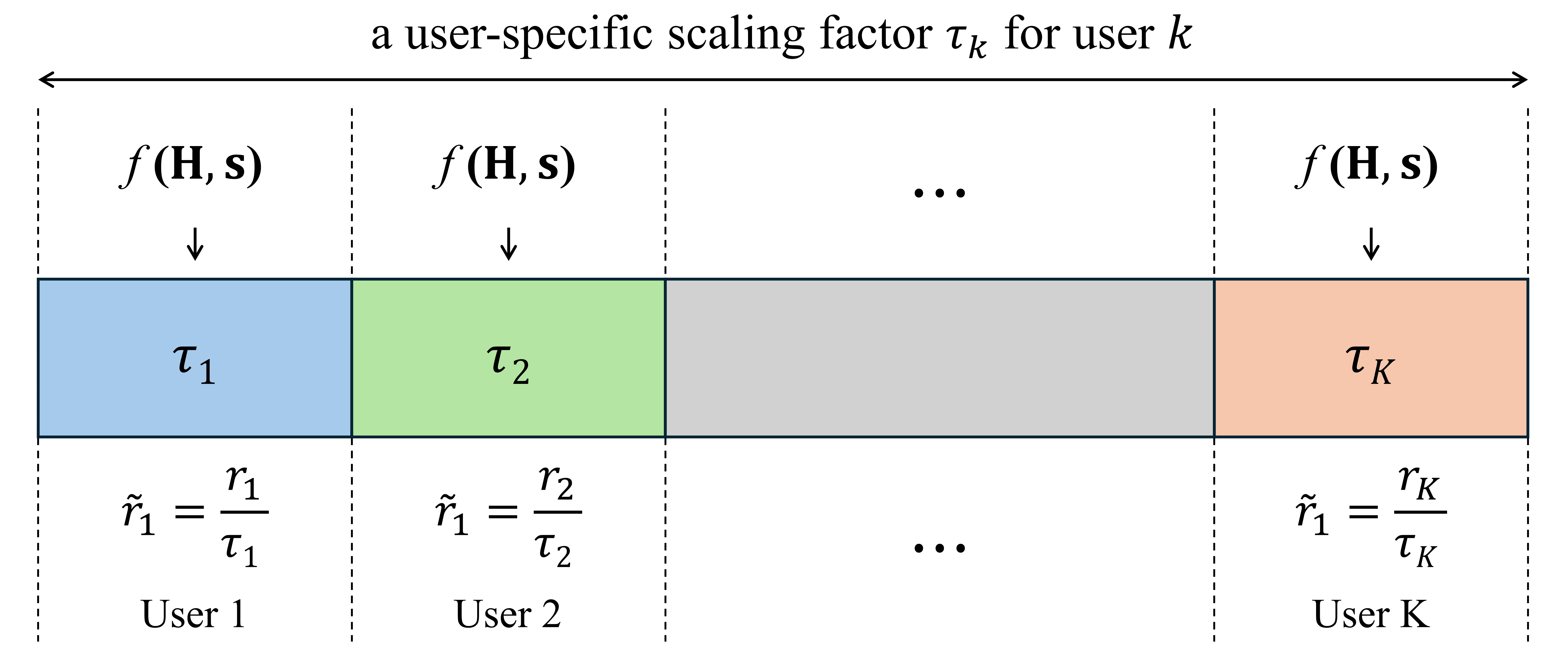}%
        \label{all2}%
    }
    \caption{A comparison between different SLP schemes.}
    \label{all12}
\end{figure}

To overcome the limitations caused by the common scaling factor, we therefore propose a 
user-specific SLP (U-SLP) scheme for a multi-user multiple-input single-output
(MU-MISO) communication system. Specifically, the proposed U-SLP scheme assigns a user-specific
scaling factor to each user to improve the performance of SLP for a multi-level modulation scenario,
as depicted in Fig.~\ref{all12}.
The main contributions of this paper are summarized
as follows:
\begin{enumerate}
    \item
    We propose the U-SLP framework
    for QAM-modulated MU-MISO downlink systems.
    Compared with conventional SLP in which all users share an identical scaling factor,
    the proposed scheme assigns a user-specific scaling factor to each user while
    preserving the CI conditions.
    By analyzing the
    noise variance after receiver scaling and its connection with the scaling factors,
    we formulate a novel U-SLP optimization problem that minimizes the
    effective noise variance under the CI constraint.

    \item
    We transform the U-SLP optimization problem by
    eliminating the precoding matrix through KKT conditions of 
    the power minimization subproblem.
    By leveraging the real-valued representation of the
    user-specific scaling factors and nonnegative
    outer-constellation perturbations, we express
    the transmit power as a quadratic form with respect to user-specific scaling factors and outer-component
perturbation magnitudes.
    The resulting objective of the minimization problem becomes the term of the
    transmit power with an inverse-square
    user-scaling penalty.

    \item
    We establish an exact convex reformulation
    of the transformed minimization problem.
    By exploiting the opposite homogeneity degrees
    of the power and penalty terms, we transform
    the objective function into an additive form
    and derive the connection
    between their global minimizers.
    We further prove that the reformulated problem
is strictly convex and admits a unique global
minimizer, even when the matrix defining the
quadratic power term is singular under the
    considered system model.

    \item

    We develop an efficient direct block coordinate descent (BCD)
    algorithm with Newton updates to solve the
    equivalent convex problem.
    The algorithm alternates between closed-form
    nonnegative coordinate updates for the
    outer-constellation perturbations and scalar
    Newton updates for the user-specific scaling
    factors.
    This method avoids involving a
    general convex solver and directly recovers the transmit
    signal and receiver scaling factors.

\end{enumerate}

Simulation results verify that
compared with linear precoding methods, including ZF and RZF,
and conventional SLP schemes, the proposed U-SLP scheme
significantly improves the BER performance, particularly for higher-order QAM.
We further examine the effective noise variance across users
after receiver scaling to illustrate how the proposed scheme
alleviates the noise amplification effect.

The rest of this paper is organized as follows.
Section~\ref{sec:system_model} introduces the
MU-MISO system model, the QAM CI conditions,
and the conventional SLP formulation.
Section~\ref{sec:uslp_formulation} presents the
proposed user-specific scaling framework and
formulates the average effective noise variance
minimization problem.
Section~\ref{sec:convexification} derives the
reduced formulation of the U-SLP problem, establishes its exact
convex reformulation, and analyzes the existence
and uniqueness of the optimal solution.
Section~\ref{sec:direct_p4_bcd} develops a
direct BCD algorithm with Newton updates to solve the U-SLP problem.
Section~\ref{sec:simulations} presents the
simulation results, and
Section~\ref{sec:conclusion} concludes the paper.

\textit{Notations:}
Boldface lowercase and uppercase letters denote
vectors and matrices, respectively.
$\mathbb R^{m\times n}$ and $\mathbb C^{m\times n}$
denote the spaces of real-valued and complex-valued
$m\times n$ matrices, respectively.
The superscripts $(\cdot)^T$, $(\cdot)^H$, and
$(\cdot)^{-1}$ denote the transpose, conjugate
transpose, and matrix inverse, respectively.
$\operatorname{Re}\{\cdot\}$ and
$\operatorname{Im}\{\cdot\}$ denote the real and
imaginary parts, respectively, and $j=\sqrt{-1}$
is the imaginary unit.
$\|\cdot\|_2$ denotes the Euclidean norm of a vector,
and $\|\cdot\|_F$ denotes the Frobenius norm
of a matrix.
$\operatorname{diag}(\mathbf a)$ denotes the
diagonal matrix formed from the entries of
$\mathbf a$.
$\mathbf I_n$ denotes the $n\times n$ identity
matrix, while $\mathbf 1$ and $\mathbf 0$ denote
all-one and all-zero vectors or matrices of
appropriate dimensions.
For a Hermitian matrix $\mathbf A$,
$\mathbf A\succeq\mathbf 0$ and
$\mathbf A\succ\mathbf 0$ indicate positive
semidefiniteness and positive definiteness,
respectively.
$\lambda_{\min}(\mathbf A)$ denotes the smallest
eigenvalue of $\mathbf A$, and $\nabla^2 f$
denotes the Hessian of a real-valued function $f$.
$|\mathcal A|$ denotes the cardinality of a set
$\mathcal A$, and $\operatorname{sign}(\cdot)$
denotes the sign function.

\section{System Model and Conventional SLP}
\label{sec:system_model}

\subsection{System Model}

Consider a downlink MU-MISO system where a BS equipped with $N_t$ transmit antennas 
simultaneously serves $K$ single-antenna users ($K \le N_t$), 
indexed by $\mathcal{K} \triangleq \{1, 2, \dots, K\}$, where perfect CSI is assumed 
to be available at the BS. The data symbol vector is drawn from a normalized $M$-QAM 
constellation, denoted as $\mathbf{s} = [s_1, s_2, \dots, s_K]^T \in \C^{K \times 1}$. 
The transmitted signal vector $\mathbf{x} \in \C^{N_t \times 1}$ is written as
\begin{equation}
\mathbf{x} = \mathbf{P}\mathbf{s} = \sum_{i=1}^K \mathbf{p}_i s_i,
\label{eq:tx_signal}
\end{equation}
where $\mathbf{P} = [\mathbf{p}_1, \mathbf{p}_2, \dots, \mathbf{p}_K] \in \C^{N_t \times K}$ is the 
precoding matrix. 
The transmitted signal is subject to the symbol-level transmit power 
constraint $\norm{\mathbf{x}}_2^2 = \norm{\mathbf{P}\mathbf{s}}_2^2 \le p_0$, where $p_0$ is 
the maximum transmit power budget per symbol slot.

The received signal at the $k$-th user is given by
\begin{align}
r_k &= \mathbf{h}_k^T\mathbf{x} + n_k \nonumber\\
&= \mathbf{h}_k^T\mathbf{p}_k s_k + \sum_{i=1,\, i\neq k}^K \mathbf{h}_k^T\mathbf{p}_i s_i + n_k, \quad \forall k \in \mathcal{K},
\label{eq:rx_signal_k}
\end{align}
where $\mathbf{h}_k \in \C^{N_t \times 1}$ denotes the flat-fading Rayleigh channel vector 
from the BS to user $k$, and $n_k \sim \mathcal{CN}(0, \sigma_n^2)$ is the additive white 
Gaussian noise (AWGN) at user $k$. 
Stacking the received signals of all $K$ users 
into $\mathbf{r} = [r_1, r_2, \dots, r_K]^T \in \C^{K \times 1}$ and 
defining $\mathbf{H} = [\mathbf{h}_1, \mathbf{h}_2, \dots, \mathbf{h}_K]^T \in \C^{K \times N_t}$ 
and $\mathbf{n} = [n_1, n_2, \dots, n_K]^T $, the 
received signal vector across all users is expressed as
\begin{equation}
\mathbf{r} = \mathbf{H}\mathbf{x} + \mathbf{n} = \mathbf{H}\mathbf{P}\mathbf{s} + \mathbf{n}.
\label{eq:rx_signal_whole}
\end{equation}

\subsection{CI Metric for QAM}

\begin{figure}[!t]
\centering
\includegraphics[width=2.5in]{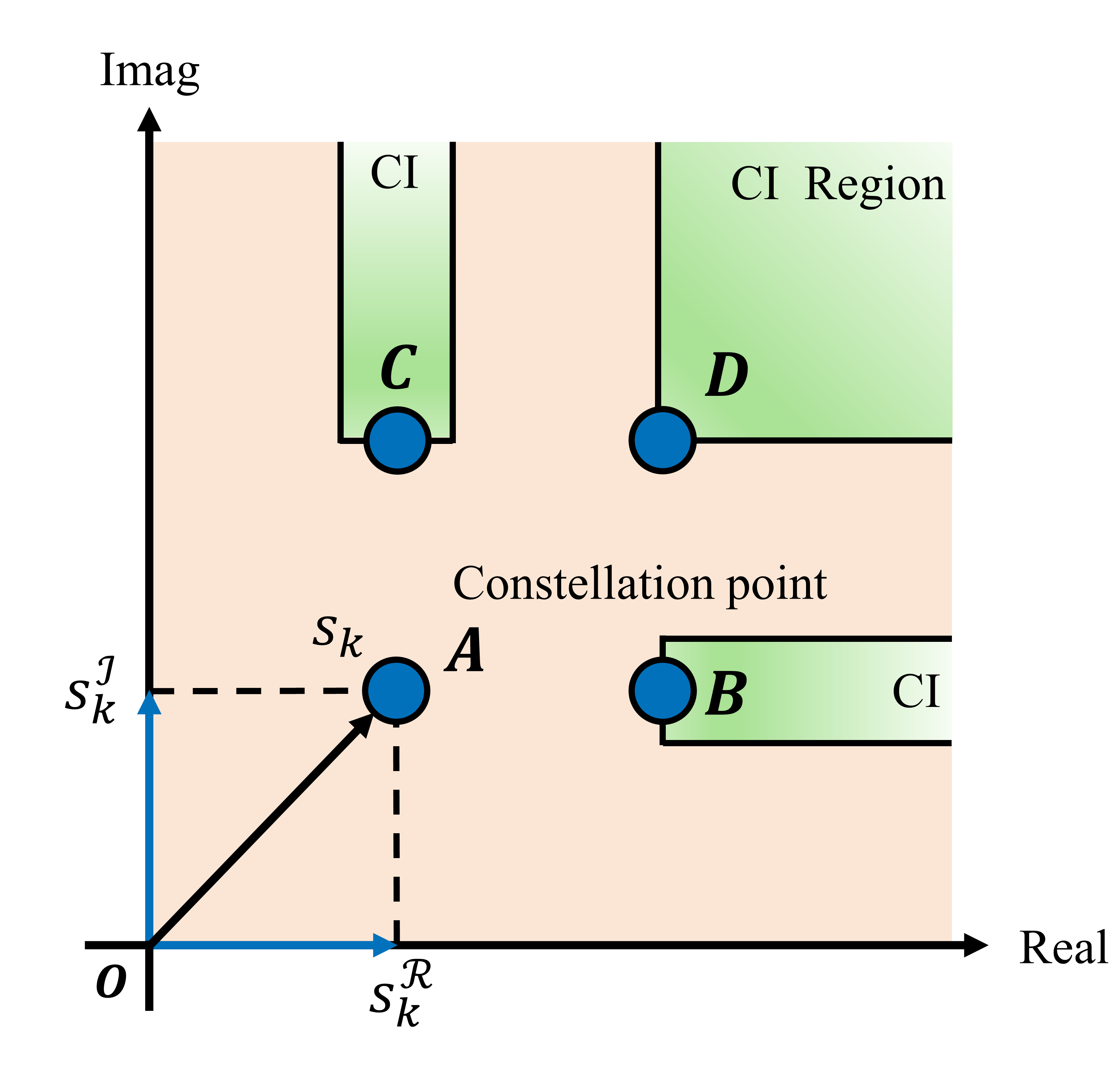}
\caption{QAM constellation and CI metric based on symbol scaling.}
\label{CI}
\end{figure}

For a generic QAM constellation, the
symbol-scaling metric is usually employed for CI precoding. Fig.~\ref{CI} presents one quadrant of a 
nominal 16QAM constellation as an example, where the constellation points of 16QAM can be divided 
into four categories:
\begin{enumerate}
    \item ‘Type A’: constellation points that cannot exploit CI;
    \item ‘Type B’: constellation points whose real part can exploit CI;
    \item ‘Type C’: constellation points whose imaginary part can exploit CI;
    \item ‘Type D’: constellation points whose real and imaginary parts can both exploit CI.
\end{enumerate}

Following the symbol-scaling approach in \cite{LAQAM}, the noiseless received signal is expressed in terms of 
the real and imaginary components. Specifically, decompose the modulated data symbols into
\begin{equation}
 s_k=s_k^{\mathcal R}+s_k^{\mathcal I},\qquad
 s_k^{\mathcal R}=\Real\{s_k\},\quad s_k^{\mathcal I}=j\Imag\{s_k\},
 \label{eq:s-components}
\end{equation}
where the imaginary unit is included in $s_k^{\mathcal I}$. The noiseless received signal can then be expressed as
\begin{equation}
 \mathbf h_k^T\mathbf P\mathbf s
 =\alpha_k^{\mathcal R}s_k^{\mathcal R}
 +\alpha_k^{\mathcal I}s_k^{\mathcal I},\qquad \forall k\in\mathcal K,
 \label{eq:CI-equality}
\end{equation}
where $\alpha_k^{\mathcal R}$ and $\alpha_k^{\mathcal I}$ are real-valued scaling coefficients.
We stack the real components first followed by the
imaginary components, and define the expanded symbol vector and scaling vector as
\begin{align}
\mathbf s_{\mathrm E}
&=
[s_1^{\mathcal R},\ldots,s_K^{\mathcal R},
 s_1^{\mathcal I},\ldots,s_K^{\mathcal I}]^T,
\label{eq:sE}\\
\bm{\upalpha}
&=
[\alpha_1^{\mathcal R},\ldots,\alpha_K^{\mathcal R},
 \alpha_1^{\mathcal I},\ldots,\alpha_K^{\mathcal I}]^T
\in\R^{2K}.
\end{align}

With the structured $\mathbf s_{\mathrm E}$ and $\bm{\upalpha}$, indices $k$ and $K+k$ correspond
to the real and imaginary components of user $k$,
respectively. 
Let $\mathcal O$ contain the indices of the components that can exploit CI, and let $\mathcal I$ 
contain the indices of the components that cannot exploit CI,
and we can obtain that
\begin{equation}
 \mathcal O\cap\mathcal I=\varnothing,\qquad
 \mathcal O\cup\mathcal I=\{1,\ldots,2K\}.
\end{equation}
By defining a common scaling factor $\eta$ for all users, the conventional CI conditions for QAM are
\begin{equation}
 \begin{cases}
 \alpha_r\ge \eta,& \forall r\in\mathcal O,\\
 \alpha_r=\eta,& \forall r\in\mathcal I.
 \end{cases}
 \label{eq:CI-bounds}
\end{equation}

For the sake of convenience,
we refer to the real or imaginary components that can exploit CI in $\mathbf s_{\mathrm E}$ and $\bm{\upalpha}$ as outer components, and those 
that cannot exploit CI in $\mathbf s_{\mathrm E}$ and $\bm{\upalpha}$ as inner components.

\subsection{Conventional SLP Formulation}

The conventional SLP design aims to maximize the common scaling 
factor $\eta$ in \eqref{eq:CI-bounds} subject to the CI conditions 
and the symbol-level transmit power budget. 
Define
\begin{equation}
\mathbf U=[\mathbf I_K,\mathbf I_K],\qquad
\mathbf D=\mathbf U\diag(\mathbf s_{\mathrm E})
\in\C^{K\times2K},
\label{eq:D}
\end{equation}
and the noiseless received signal in \eqref{eq:CI-equality} can be expressed as
\begin{equation}
\mathbf H\mathbf P\mathbf s=\mathbf D\bm{\upalpha}.
\end{equation}
The SLP problem is formulated as
\begin{subequations}
\label{eq:classic_SLP}
\begin{align}
 \mathcal P_{1}:\quad
 \max_{\mathbf P,\,\bm{\upalpha},\,\eta}\quad &\eta\label{eq:classic_SLP_obj}\\
 \mathrm{s.t.}\quad
 &\mathbf H\mathbf P\mathbf s=\mathbf D\bm{\upalpha},\label{eq:classic_SLP_signal}\\
 &\alpha_r\ge \eta,\quad r\in\mathcal O,\label{eq:classic_SLP_outer}\\
 &\alpha_r=\eta,\quad r\in\mathcal I,\label{eq:classic_SLP_inner}\\
 &\|\mathbf P\mathbf s\|_2^2\le p_0,\qquad \eta\ge0.\label{eq:classic_SLP_power}
\end{align}
\end{subequations}

If the inequalities in \eqref{eq:classic_SLP_outer} are replaced
by $\alpha_r=\eta$ for all $r\in\mathcal O$, then the solution
of the above optimization problem will reduce to a symbol-level power-normalized ZF precoder.

For conventional SLP, at the receiver side before QAM demodulation, user $k$ scales
its received signal as
\begin{equation}
\tilde r_k
=
\frac{r_k}{\eta}
=
\frac{\mathbf h_k^T\mathbf P\mathbf s+n_k}
{\eta}=
\frac{\alpha_k^{\mathcal R}}{\eta}s_k^{\mathcal R}
+
\frac{\alpha_k^{\mathcal I}}{\eta}s_k^{\mathcal I}
+
\frac{n_k}{\eta}.
\label{eq:classic_slp_rx_scaling}
\end{equation}
Under the CI constraints, the inner components
retain their nominal values after scaling, while
the outer components remain at or beyond their
nominal positions as in Fig.~\ref{CI}.

\section{User-Specific SLP Problem Formulation}
\label{sec:uslp_formulation}

In conventional SLP, all $K$ users share 
an identical scaling factor as shown in Fig.~\ref{all1}. 
When some users experience unfavorable channel conditions, 
using a common scaling factor may degrade the error-rate performance for all users.
This motivates
us to propose the U-SLP design that allows different users to adopt
different scaling factors while retaining the CI
conditions.

Specifically, we introduce a positive user-specific scaling vector
\begin{equation}
    \mathbf t=[t_1,\ldots,t_K]^T,
\quad t_k>0,\quad \forall k\in\mathcal K,
    \label{eq:uslp_t}
\end{equation}
where the same $t_k>0$ is assigned to both the real and imaginary components
of user $k$. The diagonal scaling matrix can then be expressed as
\begin{equation}
\mathbf{T} = \diag(\mathbf{t}) = \diag(t_1, t_2, \dots, t_K).
\label{eq:T_diag}
\end{equation}

In the U-SLP design, we follow \cite{CM3} and \cite{new1} to construct the precoded 
signal vector in a perturbation form, and denote
the outer-component CI perturbation vector 
by $\tilde{\mathbf{u}} \in \C^{K \times 1}$. The normalized noiseless target 
signal vector $\mathbf{z} \in \C^{K \times 1}$ is written as
\begin{equation}
\mathbf{z} = \mathbf{T}\mathbf{s} + \tilde{\mathbf{u}} = \diag(\mathbf{t})\mathbf{s} + \tilde{\mathbf{u}}.
\label{eq:z_target}
\end{equation}

To further proceed, we parameterize
the complex perturbation vector as
\begin{equation}
\begin{bmatrix}
\Real\{\tilde{\mathbf u}\}\\
\Imag\{\tilde{\mathbf u}\}
\end{bmatrix}
=
\mathbf E_{\mathcal O}\mathbf v_{\mathcal O},
\label{eq:u_v_parameterization}
\end{equation}
where
$\mathbf v_{\mathcal O}
=[v_{\mathcal O,1},\ldots,v_{\mathcal O,n_{\mathcal O}}]^T$
collects the outer-component perturbation magnitudes 
with $v_{\mathcal O,n}\ge0$ for all
$n\in\{1,\ldots,n_{\mathcal O}\}$
and $n_{\mathcal O}=|\mathcal O|$.
Let $\mathcal O=\{\ell_1,\ldots,\ell_{n_{\mathcal O}}\}$
list the outer-component indices,
where $\ell_j$ denotes the index of the $j$-th outer component.
The signed selection matrix
$\mathbf E_{\mathcal O}\in\R^{2K\times n_{\mathcal O}}$
can be defined as
\begin{equation}
[\mathbf E_{\mathcal O}]_{r,j}
=
\begin{cases}
\operatorname{sign}(\Real\{s_{\ell_j}\}),
& r=\ell_j,\; \ell_j\le K,\\
\operatorname{sign}(\Imag\{s_{\ell_j-K}\}),
& r=\ell_j,\; \ell_j>K,\\
0, & r\ne\ell_j,
\end{cases}
\label{eq:E_O_def}
\end{equation}
with $r\in\{1,\ldots,2K\}$ and
$j\in\{1,\ldots,n_{\mathcal O}\}$.
As can be observed, $\mathbf v_{\mathcal O}$ uniquely determines
$\tilde{\mathbf u}$, with zero perturbations on inner
components and outward perturbations on outer components.
With such formulation, the CI conditions is equivalent to enforcing the 
entries in $\mathbf v_{\mathcal O}$ to be nonnegative, i.e., $v_{\mathcal O,n} \ge 0$.

To express the scaled symbol vector in real form,
define the symbol basis matrix
\begin{equation}
\mathbf S_{\mathrm{mat}}
=
\begin{bmatrix}
\diag(\Real\{\mathbf s\})\\
\diag(\Imag\{\mathbf s\})
\end{bmatrix}
\in\R^{2K\times K},
\label{eq:S_mat}
\end{equation}
and
the stacked real-valued received vector
$\mathbf z_{\mathrm E}
$
can be written as
\begin{equation}
\mathbf z_{\mathrm E}
\triangleq\begin{bmatrix}
\Real\{\mathbf z\}\\
\Imag\{\mathbf z\}
\end{bmatrix}=
\mathbf S_{\mathrm{mat}}\mathbf t
+\mathbf E_{\mathcal O}\mathbf v_{\mathcal O}
=
\mathbf B\mathbf w,
\label{eq:y_R_Bw}
\end{equation}
where the combined basis matrix and variable vector
are defined as
\begin{equation}
\begin{aligned}
\mathbf B
&=
[\mathbf S_{\mathrm{mat}},\,\mathbf E_{\mathcal O}]
\in\R^{2K\times(K+n_{\mathcal O})},\\
\mathbf w
&=
\begin{bmatrix}
\mathbf t\\
\mathbf v_{\mathcal O}
\end{bmatrix}
\in\R^{K+n_{\mathcal O}}.
\end{aligned}
\label{eq:B_w_def}
\end{equation}

To minimize the effective noise variance after
receiver scaling, we first consider the transmit
power required to realize a prescribed target, i.e., $\mathbf t$ is given and assumed fixed.
Among the precoders satisfying
$\mathbf H\tilde{\mathbf P}\mathbf s=\mathbf z$,
a smaller transmit power permits a
larger common normalization factor under the
same power budget $p_0$.
Since $\mathbf t$ is fixed, this increases all
user scaling factors and reduces the
noise variance after receiver scaling.
We therefore first express the power minimization problem 
for a given target vector $\mathbf{z}$
as
\begin{subequations}
\label{eq:P1_inner}
\begin{align}
\mathcal{P}_2: \quad E(\mathbf{z}) = \min_{\tilde{\mathbf{P}}} \quad & \norm{\tilde{\mathbf{P}}\mathbf{s}}_2^2 \label{eq:P1_obj}\\
\text{s.t.} \quad & \mathbf{H}\tilde{\mathbf{P}}\mathbf{s} - \mathbf{z} = \zero. \label{eq:P1_C1}
\end{align}
\end{subequations}

In the special case where $\mathbf t=\one$ and
$\tilde{\mathbf u}=\zero$, the noiseless received signal vector becomes
$\mathbf z=\mathbf s$, and $\mathcal P_2$ yields
the conventional ZF-precoded transmit vector:
\begin{equation}
\mathbf x_{\mathrm{ZF}}^\star
=
\mathbf H^H(\mathbf H\mathbf H^H)^{-1}\mathbf s.
\end{equation}
With symbol-level power normalization, this coincides with
the ZF solution obtained from $\mathcal P_1$
where $\alpha_r=\eta$ is imposed on all components.

With the unscaled precoding matrix $\tilde{\mathbf{P}}$, the 
power-normalized precoding matrix $\mathbf{P}$ satisfying the transmit 
power budget $\norm{\mathbf{P}\mathbf{s}}_2^2 = p_0$ is given by 
\begin{equation}
\mathbf{P} = c_{\mathrm{norm}}\tilde{\mathbf{P}},
\end{equation}
where the power normalization factor is
\begin{equation}
c_{\mathrm{norm}} = \frac{\sqrt{p_0}}{\norm{\tilde{\mathbf{P}}\mathbf{s}}_2} = \sqrt{\frac{p_0}{E(\mathbf{z})}}.
\label{eq:c_norm_def}
\end{equation}

Recalling \eqref{eq:P1_C1}, the noiseless received signal 
vector is $\mathbf{H}\mathbf{P}\mathbf{s} = c_{\mathrm{norm}}\mathbf{z}$, so 
the final scaling factor of user $k$ is 
\begin{equation}
\tau_k = c_{\mathrm{norm}} t_k,
\label{eq:huifutao}
\end{equation}
and 
the effective noise variance at user $k$ is given by
\begin{equation}
\sigma_{\hat{s}_k}^2 = \frac{\sigma_n^2}{\tau_k^2} = \frac{\sigma_n^2}{c_{\mathrm{norm}}^2 t_k^2} = \frac{\sigma_n^2}{p_0}\,\norm{\tilde{\mathbf{P}}\mathbf{s}}_2^2\, t_k^{-2}.
\label{eq:post_demod_noise_var}
\end{equation}
Averaging $\sigma_{\hat{s}_k}^2$ in \eqref{eq:post_demod_noise_var} across all $K$ users yields $\frac{1}{K}\sum_{k=1}^K \sigma_{\hat{s}_k}^2 = \frac{\sigma_n^2}{p_0}\norm{\tilde{\mathbf{P}}\mathbf{s}}_2^2 \Phi(\mathbf{t})$, where the average inverse squared user-scaling penalty is defined as
\begin{equation}
\Phi(\mathbf{t}) \triangleq \frac{1}{K}\sum_{k=1}^K t_k^{-2}.
\label{eq:Phi_t_def}
\end{equation}

Dropping the constant factor $\sigma_n^2 / p_0$, we propose to minimize the 
effective noise variance across all $K$ users, which yields the 
following U-SLP problem:
\begin{subequations}
\label{eq:P2_joint}
\begin{align}
\mathcal P_3:\quad
\min_{\tilde{\mathbf P},\,\mathbf t,\,\mathbf v_{\mathcal O}}
\quad
&
F(\tilde{\mathbf P},\mathbf t)
\triangleq
\|\tilde{\mathbf P}\mathbf s\|_2^2
\left(\frac{1}{K}\sum_{k=1}^K t_k^{-2}\right)
\label{eq:P2_obj}\\
\mathrm{s.t.}\quad
&
\mathbf H\tilde{\mathbf P}\mathbf s
=
\diag(\mathbf t)\mathbf s+\tilde{\mathbf u},
\label{eq:P2_C1}\\
&
\begin{bmatrix}
\Real\{\tilde{\mathbf u}\}\\
\Imag\{\tilde{\mathbf u}\}
\end{bmatrix}
=
\mathbf E_{\mathcal O}\mathbf v_{\mathcal O},
\label{eq:P3_perturbation_constraint}\\
&
v_{\mathcal O,n}\ge0,
\quad \forall n\in\{1,\ldots,n_{\mathcal O}\},
\label{eq:P2_C2}\\
& t_k>0,\quad \forall k\in\mathcal K,
\label{eq:P3_t_positive}\\
& \frac{1}{K}\one^T\mathbf t=1.
\label{eq:P2_C3}
\end{align}
\end{subequations}
Here, the product objective in \eqref{eq:P2_obj} is invariant to positive 
rescaling of $(\tilde{\mathbf{P}}, \mathbf{t}, \mathbf{v}_{\mathcal{O}})$, 
and the linear normalization $\frac{1}{K}\one^T\mathbf{t} = 1$ in \eqref{eq:P2_C3} 
provides a normalization on $\mathbf{t}$ and avoids that $\mathbf{t}$ is optimized to infinity.

Under the U-SLP framework, the received signal at receiver $k$ is scaled as
\begin{align}
\tilde r_k
=
\frac{r_k}{\tau_k}
&=
\frac{\mathbf h_k^T\mathbf P\mathbf s+n_k}
{c_{\mathrm{norm}}t_k}
\nonumber\\
&=
\frac{
c_{\mathrm{norm}}\mathbf h_k^T\tilde{\mathbf P}\mathbf s+n_k
}{
c_{\mathrm{norm}}t_k
}
\nonumber\\
&=
s_k+\frac{\tilde u_k}{t_k}
+\frac{n_k}{c_{\mathrm{norm}}t_k}.
\label{eq:uslp_rx_scaling}
\end{align}
Compared with the conventional SLP design in
$\mathcal P_1$ where all users divide their
received signals by the common scaling factor $\eta$,
the proposed U-SLP scheme employs a user-specific
scaling factor $\tau_k=c_{\mathrm{norm}}t_k$
for user $k$ before QAM demodulation.

\section{Problem Transformation and Exact Convex Reformulation}
\label{sec:convexification}

At first glance, $\mathcal P_3$ is non-convex and difficult to solve directly, 
because its objective couples the
transmit power and the inverse-square scaling
penalty multiplicatively. In the following, we transform $\mathcal P_3$ and obtain its optimal solution.

\subsection{Problem Transformation}
Assume that the channel matrix $\mathbf{H}$ has full row 
rank with $N_t \ge K$, so that $\mathbf{H}\mathbf{H}^H$ is 
positive definite and invertible. Define the inverse matrix and its real-domain expansion as
\begin{align}
\mathbf{Q} &\triangleq \left(\mathbf{H}\mathbf{H}^H\right)^{-1} \in \C^{K \times K}, \label{eq:Q_def}\\
\mathbf{Q}_{\mathrm{E}} &\triangleq \begin{bmatrix} \Real\{\mathbf{Q}\} & -\Imag\{\mathbf{Q}\} \\ \Imag\{\mathbf{Q}\} & \Real\{\mathbf{Q}\} \end{bmatrix} \in \R^{2K \times 2K}. \label{eq:Q_R_def}
\end{align}

To eliminate the precoding matrix from the joint
optimization, we first characterize the power minimization
solution of $\mathcal P_2$ for a given target
vector $\mathbf z$.

\begin{proposition}
\label{prop:precoding_structure}

For any noiseless received vector $\mathbf{z} = \diag(\mathbf{t})\mathbf{s} + \tilde{\mathbf{u}}$, 
the optimal unscaled transmit vector $\mathbf{x}_0 = \tilde{\mathbf{P}}\mathbf{s}$ and the
corresponding unscaled precoding matrix $\tilde{\mathbf{P}}$ are given in closed form by
\begin{align}
&\mathbf x_0^\star
=\mathbf H^H\mathbf Q\mathbf z,
\label{eq:x0_closed}\\
&\tilde{\mathbf P}^\star
=
\frac{\mathbf x_0^\star\mathbf s^H}
{\mathbf s^H\mathbf s}
=
\frac{\mathbf H^H\mathbf Q\mathbf z\mathbf s^H}
{\mathbf s^H\mathbf s},
\label{eq:P_bar_closed}
\end{align}
where $\mathbf{Q} = \left(\mathbf{H}\mathbf{H}^H\right)^{-1}$.
\end{proposition}

\begingroup
\makeatletter
\renewcommand{\@addpunct}[1]{}
\makeatother
\begin{proof}[Proof:]
See Appendix~\ref{app:precoding_structure}.
\end{proof}
\endgroup

Proposition~\ref{prop:precoding_structure} allows the
precoding matrix to be eliminated analytically.
Substituting \eqref{eq:P_bar_closed} into \eqref{eq:P1_obj} 
and using $\mathbf{z}_{\mathrm{E}} = \mathbf{B}\mathbf{w}$ from \eqref{eq:y_R_Bw}, the 
minimum transmit power $E(\mathbf{z}) = \norm{\tilde{\mathbf{P}}\mathbf{s}}_2^2$ reduces 
to a unified real quadratic form:
\begin{align}
E(\mathbf{z}) &= \mathbf{z}^H\mathbf{Q}\mathbf{z} = \mathbf{z}_{\mathrm{E}}^T\mathbf{Q}_{\mathrm{E}}\mathbf{z}_{\mathrm{E}} = \mathbf{w}^T\mathbf{M}\mathbf{w} \nonumber\\
&= \mathbf{t}^T\mathbf{M}_{tt}\mathbf{t} + 2\mathbf{t}^T\mathbf{M}_{tv}\mathbf{v}_{\mathcal{O}} + \mathbf{v}_{\mathcal{O}}^T\mathbf{M}_{vv}\mathbf{v}_{\mathcal{O}},
\label{eq:E_wMw}
\end{align}
where the $(K + n_{\mathcal{O}}) \times (K + n_{\mathcal{O}})$ symmetric 
positive semidefinite coupling matrix $\mathbf{M}$ is partitioned into a block matrix:
\begin{equation}
\mathbf{M} \triangleq \mathbf{B}^T\mathbf{Q}_{\mathrm{E}}\mathbf{B} = \begin{bmatrix} \mathbf{M}_{tt} & \mathbf{M}_{tv} \\ \mathbf{M}_{vt} & \mathbf{M}_{vv} \end{bmatrix},
\label{eq:M_def}
\end{equation}
in which we have
\begin{subequations}
\begin{align}
& \mathbf{M}_{tt} = \mathbf{S}_{\mathrm{mat}}^T\mathbf{Q}_{\mathrm{E}}\mathbf{S}_{\mathrm{mat}} \in \R^{K \times K},\\
& \mathbf{M}_{tv} = \mathbf{M}_{vt}^T = \mathbf{S}_{\mathrm{mat}}^T\mathbf{Q}_{\mathrm{E}}\mathbf{E}_{\mathcal{O}} \in \R^{K \times n_{\mathcal{O}}},\\
& \mathbf{M}_{vv} = \mathbf{E}_{\mathcal{O}}^T\mathbf{Q}_{\mathrm{E}}\mathbf{E}_{\mathcal{O}} \in \R^{n_{\mathcal{O}} \times n_{\mathcal{O}}}.
\end{align}
\end{subequations}

For a fixed feasible $(\mathbf t,\mathbf v_{\mathcal O})$,
the term $\Phi(\mathbf t)$ defined in \eqref{eq:Phi_t_def} is strictly positive.
Therefore, minimizing the joint objective over
$\tilde{\mathbf P}$ is equivalent to solving the
power minimization problem $\mathcal P_2$.
Substituting \eqref{eq:E_wMw} into the joint
formulation of $\mathcal P_3$ in \eqref{eq:P2_joint}
eliminates $\tilde{\mathbf P}$ and yields the
following equivalent formulation:
\begin{subequations}
\label{eq:P3_reduced}
\begin{align}
\mathcal{P}_4: \quad \min_{\mathbf{w} = [\mathbf{t}^T,\, \mathbf{v}_{\mathcal{O}}^T]^T} \quad & J(\mathbf{w}) = \left(\mathbf{w}^T\mathbf{M}\mathbf{w}\right)\left(\frac{1}{K}\sum_{k=1}^K w_k^{-2}\right) \label{eq:P3_obj}\\
\text{s.t.} \quad & w_k > 0, \quad k = 1, \dots, K, \label{eq:P3_C1}\\
& w_j \ge 0, \quad j = K+1, \dots, K+n_{\mathcal{O}}, \label{eq:P3_C2}\\
& \frac{1}{K}\sum_{k=1}^K w_k = 1. \label{eq:P3_C3}
\end{align}
\end{subequations}
The normalization constraint
$\frac{1}{K}\mathbf1^T\mathbf t=1$ in
\eqref{eq:P2_C3} is equivalently written as
$\frac{1}{K}\sum_{k=1}^{K}w_k=1$,
since the first $K$ entries of $\mathbf w$
are precisely the $K$ entries of $\mathbf t$.

Once an optimal vector $\mathbf{w}^\star = [(\mathbf{t}^\star)^T, (\mathbf{v}_{\mathcal{O}}^\star)^T]^T$ is 
obtained, the expanded real-valued received signal vector 
is formed as $\mathbf{z}_{\mathrm{E}}^\star = \mathbf{B}\mathbf{w}^\star$, 
and the complex-valued vector is given by 
\begin{equation}
\mathbf{z}^\star = [\mathbf z_{\mathrm E}^\star]_{1:K} + j\,[\mathbf z_{\mathrm E}^\star]_{K+1:2K}.
\end{equation}

The transmit vector $\mathbf{x}$ is recovered as
\begin{equation}
\mathbf x
=
c_{\mathrm{norm}}\mathbf x_0
=
\frac{\sqrt{p_0}\,\mathbf H^H\mathbf Q\mathbf z^\star}
{\|\mathbf H^H\mathbf Q\mathbf z^\star\|_2},
\label{eq:x0_cnorm_rec}
\end{equation}
where $\mathbf x_0=\mathbf H^H\mathbf Q\mathbf z^\star$
and $c_{\mathrm{norm}}$ is defined in
\eqref{eq:c_norm_def}.
The final precoding matrix $\mathbf{P}$ and the 
demodulation scaling vector $\bm{\uptau}$ are 
then recovered in closed form via \eqref{eq:huifutao} and \eqref{eq:P_bar_closed} as

\begin{equation}
\mathbf P
=
\frac{\mathbf x\mathbf s^H}{\mathbf s^H\mathbf s},
\qquad
\bm{\uptau}
=
\frac{\sqrt{p_0}\,\mathbf t^\star}
{\|\mathbf H^H\mathbf Q\mathbf z^\star\|_2}.
\label{eq:x_P_rec}
\end{equation}

\subsection{Convex Reformulation}

Although the objective $J(\mathbf{w})$ in \eqref{eq:P3_obj} is the product of two convex functions and does not directly yield a convex formulation on the hyperplane $\frac{1}{K}\one^T\mathbf{t} = 1$, we now show that $\mathcal{P}_4$ admits an exactly equivalent convex reformulation.

For any $\beta>0$, consider the scaled vector
$\tilde{\mathbf{w}} = [\tilde{\mathbf{t}}^T, \tilde{\mathbf{v}}_{\mathcal{O}}^T]^T = \beta\mathbf{w}$, where
$\tilde{\mathbf t}=\beta\mathbf t$ and
$\tilde{\mathbf v}_{\mathcal O}
=\beta\mathbf v_{\mathcal O}$.
The quadratic power term satisfies
$\tilde{\mathbf w}^T\mathbf M\tilde{\mathbf w}
=\beta^2\mathbf w^T\mathbf M\mathbf w$.
It is therefore homogeneous of degree $+2$.
In contrast, the inverse-square penalty satisfies
$\Phi(\tilde{\mathbf t})=\beta^{-2}\Phi(\mathbf t)$
and is homogeneous of degree $-2$.
Consequently, the product objective satisfies
\begin{equation}
J(\beta\mathbf w)
=
\bigl(\beta^2\mathbf w^T\mathbf M\mathbf w\bigr)
\bigl(\beta^{-2}\Phi(\mathbf t)\bigr)
=
J(\mathbf w),
\quad \forall\beta>0,
\label{eq:J_degree_zero}
\end{equation}
which means $J(\mathbf{w})$ is homogeneous of 
degree zero and constant along every ray in the convex 
cone 
\begin{equation}
\mathcal C\triangleq
\left\{
\begin{bmatrix}
\mathbf t\\
\mathbf v_{\mathcal O}
\end{bmatrix}
\;\middle|\;
\begin{aligned}
&t_k>0,\quad \forall k\in\mathcal K,\\
&v_{\mathcal O,n}\ge0,\quad
\forall n\in\{1,\ldots,n_{\mathcal O}\}
\end{aligned}
\right\}.
\end{equation}
Therefore, the hyperplane constraint $\frac{1}{K}\one^T\mathbf{t} = 1$ 
in \eqref{eq:P3_C3} acts solely as a gauge normalization that selects 
a unique representative point on each ray in $\mathcal{C}$.

With the arithmetic-geometric mean (AM-GM) variational identity, for any $\mathbf{w} \in \mathcal{C}$, the square root of the product objective $J(\mathbf{w})$ can be expressed as the minimum of an additive function along the ray $\{\beta\mathbf{w} : \beta > 0\}$:
\begin{align}
2\sqrt{J(\mathbf{w})} &= 2\sqrt{\left(\mathbf{w}^T\mathbf{M}\mathbf{w}\right)\Phi(\mathbf{t})} \nonumber\\
&= \min_{\beta > 0} \left\{ \beta^2 \left(\mathbf{w}^T\mathbf{M}\mathbf{w}\right) + \beta^{-2}\Phi(\mathbf{t}) \right\} \nonumber\\
&= \min_{\beta > 0} \left\{ (\beta\mathbf{w})^T\mathbf{M}(\beta\mathbf{w}) + \frac{1}{K}\sum_{k=1}^K (\beta t_k)^{-2} \right\}.
\label{eq:AM_GM_variational}
\end{align}

Since the square-root function is monotonically
increasing, minimizing $J(\mathbf w)$ is
equivalent to minimizing $2\sqrt{J(\mathbf w)}$.
Moreover, each positive scaling ray in
$\mathcal C$ contains exactly one candidate
satisfying $\frac{1}{K}\one^T\mathbf t=1$.
Consequently, minimizing the right-hand side of
\eqref{eq:AM_GM_variational} over these normalized
candidates with any positive scaling
is equivalent to the minimization over all
$\tilde{\mathbf w}\in\mathcal C$.
This yields the following additive reformulation of the problem,
which preserves the optimal scaling directions:
\begin{subequations}
\label{eq:P4_convex}
\begin{align}
\mathcal{P}_5: \quad \min_{\tilde{\mathbf{w}} = [\tilde{\mathbf{t}}^T,\, \tilde{\mathbf{v}}_{\mathcal{O}}^T]^T} \quad & G(\tilde{\mathbf{w}}) \triangleq \tilde{\mathbf{w}}^T\mathbf{M}\tilde{\mathbf{w}} + \frac{1}{K}\sum_{k=1}^K \tilde{t}_k^{-2} \label{eq:P4_obj}\\
\text{s.t.}\quad
& \tilde t_k>0,\quad \forall k\in\mathcal K,
\label{eq:P4_C1}\\
& \tilde v_{\mathcal O,n}\ge0,\quad
\forall n\in\{1,\ldots,n_{\mathcal O}\}.
\label{eq:P5_v_nonnegative}
\end{align}
\end{subequations}

The reformulation removes the mean-scaling
normalization while retaining the positivity
and nonnegativity constraints.
Its optimal objective value satisfies
$G^\star=2\sqrt{J^\star}$, where $J^\star$
and $G^\star$ denote the optimal objective values of
$\mathcal P_4$ and $\mathcal P_5$, respectively.

\subsection{Strict Convexity and Optimal Solution Recovery}

Although $\mathbf M$ may be singular, the inverse-square
term provides additional curvature in the user-scaling
variables. The following proposition establishes that
the combined objective is strictly convex and that
its minimum is attained.

\begin{proposition}
\label{prop:P4_convexity}
The objective $G$ is strictly convex on $\mathcal C$,
and $\mathcal P_5$ admits a unique global minimizer
$\tilde{\mathbf w}^\star$.
\end{proposition}

\begingroup
\makeatletter
\renewcommand{\@addpunct}[1]{}
\makeatother
\begin{proof}[Proof:]
See Appendix~\ref{pro2}.
\end{proof}
\endgroup

Having proved the existence and uniqueness of
the solution to $\mathcal P_5$, we next 
establish the connection between the solution of $\mathcal P_5$ and
the original normalized problem
$\mathcal P_4$. The scaling invariance property in
\eqref{eq:J_degree_zero} leads to the following
recovery rule.

\begin{proposition}
\label{prop:P3_P4_equivalence}
Let $\tilde{\mathbf w}^\star$ be the unique global minimizer
of $\mathcal P_5$. Then $\mathcal P_4$ admits a unique global
minimizer given by
\begin{equation}
\mathbf w^\star=\frac{\tilde{\mathbf w}^\star}
{\frac{1}{K}\one^T\tilde{\mathbf t}^\star}.
\label{eq:w_star_from_P4}
\end{equation}
\end{proposition}

\begingroup
\makeatletter
\renewcommand{\@addpunct}[1]{}
\makeatother
\begin{proof}[Proof:]
See Appendix~\ref{app:equivalence}.
\end{proof}
\endgroup

Propositions~\ref{prop:P4_convexity}
and~\ref{prop:P3_P4_equivalence} establish that
$\mathcal P_4$ can be solved globally through
the strictly convex problem $\mathcal P_5$.
The transmit signal and receiver scaling factors
then follow from \eqref{eq:x0_cnorm_rec}
and \eqref{eq:x_P_rec}.

\section{The Direct BCD-Newton Algorithm}
\label{sec:direct_p4_bcd}

The additive objective of $\mathcal P_5$ allows the
outer-component perturbations and user-specific scaling factors
to be updated through scalar subproblems.
In particular, the coefficient of the inverse-power
term in each user-specific scaling stationarity equation is
constant, and no mean-scaling normalization is required
during the iterations.
Therefore, we develop an efficient BCD
implementation using exact coordinate updates for the
perturbation variables and a fixed number of Newton
updates for further complexity reduction.

\subsection{Initialization and Outer-Component Updates}

We initialize
$\tilde{\mathbf t}^{(0)}=\beta_0\one$
and $\tilde{\mathbf v}_{\mathcal O}^{(0)}=\zero$.
Along this initial ray, the objective satisfies
\begin{equation}
G\left(
\begin{bmatrix}
\beta\one\\ \zero
\end{bmatrix}
\right)
=
\beta^2\one^T\mathbf M_{tt}\one+\beta^{-2}.
\end{equation}
Minimizing over $\beta>0$ gives
\begin{equation}
\beta_0
=
\left(\one^T\mathbf M_{tt}\one\right)^{-1/4}>0.
\label{eq:p4_bcd_initial_scale}
\end{equation}

For fixed $\tilde{\mathbf t}$ and all perturbation
coordinates except $\tilde v_{\mathcal O,j}$,
let $v$ denote the coordinate being optimized.
The objective of $\mathcal P_5$ can then be written as
\begin{equation}
q_j(v)=a_jv^2+2b_jv+c_j,
\label{eq:p4_v_subproblem}
\end{equation}
where $c_j$ can be expressed as
\begin{equation}
\begin{aligned}
c_j
={}&
\tilde{\mathbf t}^{T}\mathbf M_{tt}\tilde{\mathbf t}
+\frac{1}{K}\sum_{k=1}^{K}\tilde t_k^{-2}
\\
&+
2\sum_{\substack{\ell=1\\\ell\ne j}}^{n_{\mathcal O}}
[\mathbf M_{vt}\tilde{\mathbf t}]_{\ell}
\tilde v_{\mathcal O,\ell}
\\
&+
\sum_{\substack{\ell=1\\\ell\ne j}}^{n_{\mathcal O}}
\sum_{\substack{i=1\\i\ne j}}^{n_{\mathcal O}}
[\mathbf M_{vv}]_{\ell i}
\tilde v_{\mathcal O,\ell}
\tilde v_{\mathcal O,i}.
\end{aligned}
\label{eq:p4_v_constant}
\end{equation}
Obviously, $c_j$ is independent of $v$ and therefore
does not affect the minimizer of the scalar
subproblem. The remaining coefficients are given by
\begin{align}
a_j
&=[\mathbf M_{vv}]_{jj}>0,
\label{eq:p4_v_diagonal}\\
b_j
&=
[\mathbf M_{vt}\tilde{\mathbf t}]_j
+
\sum_{\substack{\ell=1\\\ell\ne j}}^{n_{\mathcal O}}
[\mathbf M_{vv}]_{j\ell}
\tilde v_{\mathcal O,\ell}.
\label{eq:p4_v_residual}
\end{align}
The positivity of $a_j$ follows from
$\mathbf Q_{\mathrm E}\succ\mathbf0$ and the
nonzero entries in the column of $\mathbf E_{\mathcal O}$.
The exact minimizer subject to $v\ge0$ is
\begin{equation}
\tilde v_{\mathcal O,j}
\leftarrow
\max\left\{0,-\frac{b_j}{a_j}\right\}.
\label{eq:p4_v_update}
\end{equation}

The coordinates are updated iteratively using the
latest available values.
For each fixed $\tilde{\mathbf t}$, the vector
$\mathbf b_v=\mathbf M_{vt}\tilde{\mathbf t}$
is evaluated once and reused during
$N_{\mathrm{in}}$ coordinate sweeps.
When $n_{\mathcal O}=0$, which corresponds to the case when no outer-constellation
points are modulated for QAM, 
the perturbation updates
are omitted.

\subsection{Newton Updates for User-Specific Scaling Factors}

After updating $\tilde{\mathbf v}_{\mathcal O}$,
we update the entries of $\tilde{\mathbf t}$
sequentially.
For fixed values of all coordinates except
$\tilde t_k$, omitting terms independent of $t$
gives the scalar subproblem
\begin{equation}
\min_{t>0}\quad
g_k(t)
=
m_kt^2+2b_{t,k}t+\frac{1}{K}t^{-2},
\label{eq:p4_t_subproblem}
\end{equation}
where
\begin{align}
m_k
&=[\mathbf M_{tt}]_{kk}>0,
\label{eq:p4_t_diagonal}\\
b_{t,k}
&=
\sum_{\substack{\ell=1\\\ell\ne k}}^K
[\mathbf M_{tt}]_{k\ell}\tilde t_\ell
+
[\mathbf M_{tv}\tilde{\mathbf v}_{\mathcal O}]_k.
\label{eq:p4_t_residual}
\end{align}
In \eqref{eq:p4_t_subproblem}, $m_k>0$ because the $k$-th column of
$\mathbf S_{\mathrm{mat}}$ is nonzero and
$\mathbf Q_{\mathrm E}\succ\mathbf0$.

By deriving the derivative of $g_k(t)$ with respect to $t$ and equaling it to $0$,
we obtain
\begin{equation}
\begin{aligned}
&f_k(t) \triangleq g_k'(t) = 0\\
&\Rightarrow\quad
2m_k t + 2b_{t,k} - \frac{2}{K}t^{-3} = 0\\
&\Rightarrow\quad
m_k t + b_{t,k} - \frac{1}{K}t^{-3} = 0.
\end{aligned}
\label{eq:p4_t_stationarity}
\end{equation}
As a step further, the derivative of $f_k(t)$ satisfies
\begin{equation}
f_k'(t)
=
2m_k+\frac{6}{K}t^{-4}>0.
\label{eq:p4_t_derivative}
\end{equation}
We then observe that
$f_k(t)\to-\infty$ as $t\to0^+$ and
$f_k(t)\to+\infty$ as $t\to+\infty$.
Therefore, a unique and positive solution 
of $t$ exists for \eqref{eq:p4_t_stationarity}, 
which is the unique minimizer of
\eqref{eq:p4_t_subproblem}.

Applying Newton's method to
\eqref{eq:p4_t_stationarity} gives
\begin{equation}
t^+
=
t-\frac{f_k(t)}{f_k'(t)}
=
\frac{\frac{4}{K}t^{-3}-b_{t,k}}
{m_k+\frac{3}{K}t^{-4}}.
\label{eq:p4_full_newton}
\end{equation}

To maintain the scaling variables strictly positive during the
Newton iterations, we incorporate a positive truncation threshold
$t_{\mathrm{lb}}$ into the Newton update:
\begin{equation}
t
\leftarrow
\max\left\{
t_{\mathrm{lb}},
\frac{\frac{4}{K}t^{-3}-b_{t,k}}
{m_k+\frac{3}{K}t^{-4}}
\right\},
\label{eq:p4_clipped_newton}
\end{equation}
where $t_{\mathrm{lb}}=\varepsilon_{\mathrm{pos}}\beta_0$ and
$\varepsilon_{\mathrm{pos}}>0$ specifies the truncation level
corresponding to the initial scaling value. 
This prevents undefined inverse-power
evaluations caused by nonpositive Newton candidates.

Starting from $t=\tilde t_k$, we apply
$N_{\mathrm{nw}}$ updates of
\eqref{eq:p4_clipped_newton} with $m_k$ and $b_{t,k}$
being fixed to obtain an approximate solution of
the scalar subproblem. The resulting value replaces
$\tilde t_k$ before proceeding to the next user,
so each coordinate update uses the latest available
user-scaling values.

\subsection{Overall Algorithm}

The algorithm performs $N_{\mathrm{out}}$ outer
iterations. Each outer iteration consists of
$N_{\mathrm{in}}$ cyclic sweeps over the perturbation
coordinates, followed by one sweep over the
user-scaling coordinates. For each user,
$N_{\mathrm{nw}}$ Newton updates are performed
with the other coordinates fixed.

After the prescribed number of iterations, the
algorithm returns an approximate solution
$\hat{\mathbf w}
=[\hat{\mathbf t}^T,\hat{\mathbf v}_{\mathcal O}^T]^T$.
For the final iterate with
$\hat t_k>0$ for all $k\in\mathcal K$,
the corresponding noiseless received signal is constructed as
\begin{equation}
\hat{\mathbf z}_{\mathrm E}
=
\mathbf B\hat{\mathbf w},
\qquad
\hat{\mathbf z}
=
[\hat{\mathbf z}_{\mathrm E}]_{1:K}
+j[\hat{\mathbf z}_{\mathrm E}]_{K+1:2K}.
\label{eq:p4_target_recovery}
\end{equation}

With the obtained $\hat{\mathbf z}$ and
$\hat{\mathbf t}$, the precoding matrix, transmit
vector, and receiver scaling factors are recovered by normalizing 
the transmit power to $p_0$ with \eqref{eq:x0_cnorm_rec} and \eqref{eq:x_P_rec}.
The complete procedure is summarized in
Algorithm~\ref{alg:p4_bcd}.

\begin{algorithm}[!t]
\caption{BCD-Newton Algorithm for U-SLP}
\label{alg:p4_bcd}
\begin{algorithmic}
\State \textbf{Input:}
$\mathbf H$, $\mathbf s$, $p_0$,
$N_{\mathrm{out}}$, $N_{\mathrm{in}}$,
$N_{\mathrm{nw}}$, $\varepsilon_{\mathrm{pos}}$.
\State \textbf{Output:}
$\mathbf x$, $\mathbf P$, $\bm{\uptau}$.

\State Form $\mathbf Q$, $\mathbf Q_{\mathrm E}$,
$\mathbf E_{\mathcal O}$, and $\mathbf M$
using \eqref{eq:Q_def}, \eqref{eq:Q_R_def},
\eqref{eq:E_O_def}, and \eqref{eq:M_def}.

\State Compute $\beta_0$ using
\eqref{eq:p4_bcd_initial_scale} and set
$t_{\mathrm{lb}}=\varepsilon_{\mathrm{pos}}\beta_0$.

\State Initialize
$\tilde{\mathbf t}=\beta_0\one$ and
$\tilde{\mathbf v}_{\mathcal O}=\zero$.

\For{$r=1,\ldots,N_{\mathrm{out}}$}
    \If{$n_{\mathcal O}>0$}
        \State $\mathbf b_v\gets
        \mathbf M_{vt}\tilde{\mathbf t}$.
        \For{$\ell=1,\ldots,N_{\mathrm{in}}$}
            \For{$j=1,\ldots,n_{\mathcal O}$}
                \State $a_j\gets[\mathbf M_{vv}]_{jj}$.
                \State $b_j\gets[\mathbf b_v]_j+
                \sum_{i\ne j}
                [\mathbf M_{vv}]_{ji}
                \tilde v_{\mathcal O,i}$.
                \State $\tilde v_{\mathcal O,j}
                \gets\max\{0,-b_j/a_j\}$.
            \EndFor
        \EndFor
        \State $\mathbf q\gets
        \mathbf M_{tv}\tilde{\mathbf v}_{\mathcal O}$.
    \Else
        \State $\mathbf q\gets\zero$.
    \EndIf

    \For{$k=1,\ldots,K$}
        \State $m_k\gets[\mathbf M_{tt}]_{kk}$.
        \State $b_{t,k}\gets
        \sum_{i\ne k}[\mathbf M_{tt}]_{ki}\tilde t_i
        +q_k$.
        \State $t\gets\tilde t_k$.
        \For{$\nu=1,\ldots,N_{\mathrm{nw}}$}
            \State Update $t$ using
            \eqref{eq:p4_clipped_newton}.
        \EndFor
        \State $\tilde t_k\gets t$.
    \EndFor
\EndFor

\State Set $\hat{\mathbf t}\gets\tilde{\mathbf t}$ and
$\hat{\mathbf v}_{\mathcal O}
\gets\tilde{\mathbf v}_{\mathcal O}$.
\State Construct $\hat{\mathbf z}$ by
\eqref{eq:p4_target_recovery}, recover
$\mathbf x$, $\mathbf P$, and $\bm{\uptau}$
by \eqref{eq:x0_cnorm_rec} and \eqref{eq:x_P_rec}.
\end{algorithmic}
\end{algorithm}

\section{Simulation Results}
\label{sec:simulations}

This section evaluates the BER
of the proposed U-SLP
scheme through Monte Carlo simulations.
For simplicity, the transmit power budget is set to $p_0=1$, and the
transmit SNR is defined as
$\rho=p_0/\sigma_n^2=1/\sigma_n^2$.
Independent flat Rayleigh fading is assumed, with
$[\mathbf H]_{k,n}\sim\mathcal{CN}(0,1)$.
For the proposed BCD-Newton algorithm, we set
$N_{\mathrm{out}}=5$, $N_{\mathrm{in}}=2$,
$N_{\mathrm{nw}}=2$, and $\varepsilon_{\mathrm{pos}}=10^{-3}$.
The RZF regularization parameter is set to
$K\sigma_n^2/p_0$.

For clarity, the following abbreviations are used throughout this section:
\begin{enumerate}
    \item ‘ZF’: the traditional ZF scheme \cite{ZF1}. 
    The ZF precoded signals are
    $
    \mathbf{x}_{\mathrm{ZF}}
    = \frac{\sqrt{p_0}}{f_{\mathrm{ZF}}}
    \cdot \mathbf{H}^{H}
    \left(\mathbf{H}\mathbf{H}^{H}\right)^{-1}\mathbf{s},
    $
    where
    $
    f_{\mathrm{ZF}}
    = \left\|
    \mathbf{H}^{H}
    \left(\mathbf{H}\mathbf{H}^{H}\right)^{-1}\mathbf{s}
    \right\|_2
    $;

    \item ‘RZF’: the traditional RZF scheme \cite{ZF2}. The RZF precoded signals are
    $
    \mathbf{x}_{\mathrm{RZF}}
    = \frac{\sqrt{p_0}}{f_{\mathrm{RZF}}}
    \cdot \mathbf{H}^{H}
    \left(
    \mathbf{H}\mathbf{H}^{H}
    + \frac{K\sigma_n^2}{p_0}\mathbf I_K
    \right)^{-1}\mathbf{s},
    $
    where
    $
    f_{\mathrm{RZF}}
    = \left\|
    \mathbf{H}^{H}
    \left(
    \mathbf{H}\mathbf{H}^{H}
    + \frac{K\sigma_n^2}{p_0}\mathbf I_K
    \right)^{-1}\mathbf{s}
    \right\|_2
    $;

    \item ‘SLP’: the traditional SLP precoding \cite{LAQAM}. 
    The scaling factor for each user is denoted as $\eta_{\text{SLP}}$;
   
    \item ‘MMSE-SLP’: the minimum mean-square error
(MMSE)-based SLP \cite{MMSESLP}. 
    The scaling factor for each user is denoted as $\gamma_{\text{MMSE}}$;

    \item ‘U-SLP’: the proposed user-specific SLP solved by the BCD-Newton method in Section~\ref{sec:direct_p4_bcd}. 
    The scaling factor for user $k$ is denoted as $\tau_{k}$.

\end{enumerate}

\begin{figure}[!t]
\centering
\includegraphics[width=3.6in]{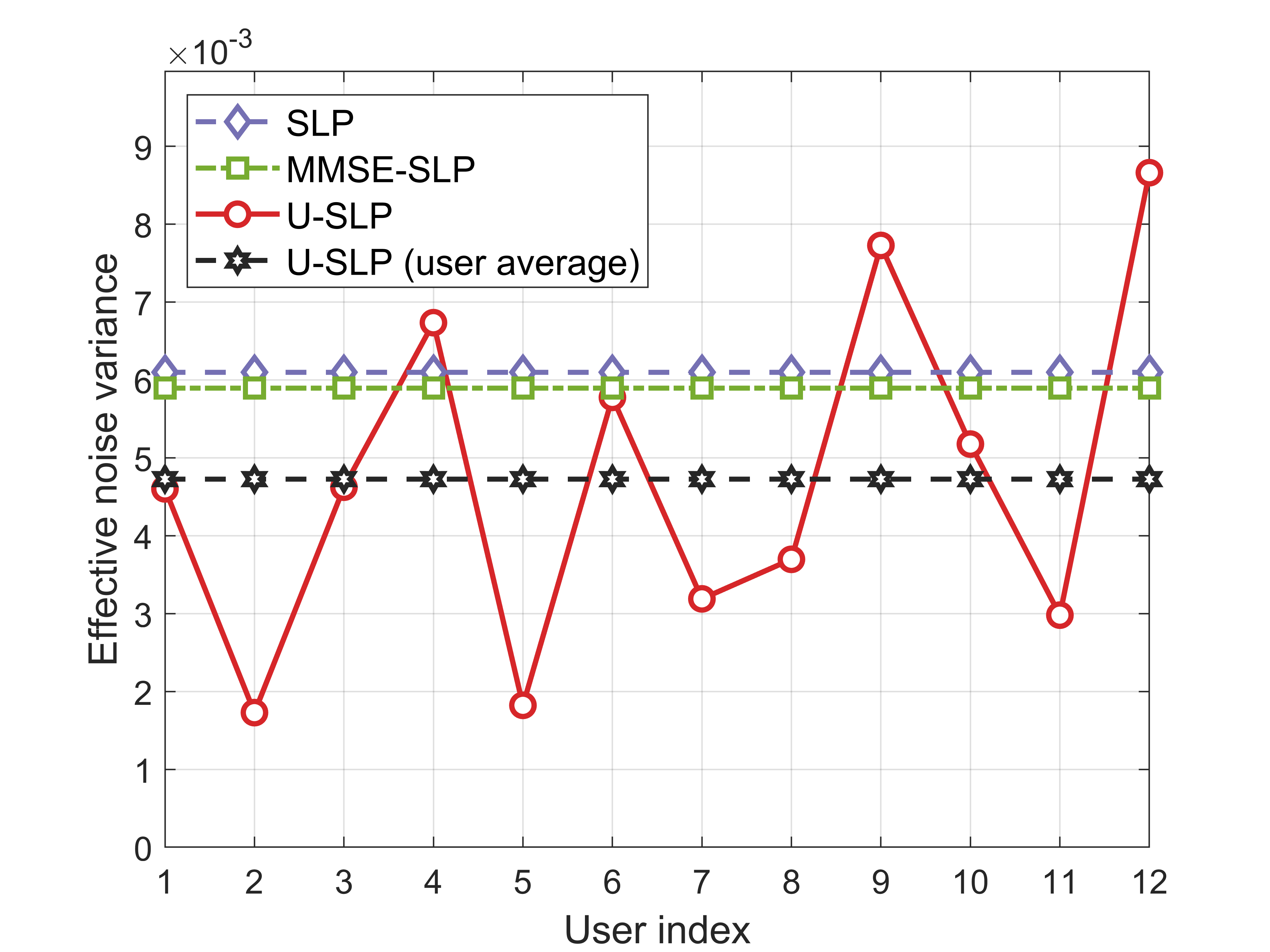}
\caption{Effective noise variance of each user, 16QAM, SNR $=30$~dB, $N_t=K=12$.}
\label{N}
\end{figure}

Fig.~\ref{N} illustrates the effective noise variance
after receiver scaling for SLP, MMSE-SLP and the proposed U-SLP schemes, using a 16QAM constellation with $N_t=K=12$,
and an SNR of $30$~dB.
For SLP and MMSE-SLP, the common receiver scaling
factors yield identical noise variances across
users, with MMSE-SLP achieving a slightly lower level
than conventional SLP.
In contrast, U-SLP employs user-specific scaling
factors, resulting in different effective noise
variances across users.
Although some users experience higher noise
variances than those obtained with SLP and
MMSE-SLP, the average effective noise variance
is substantially lower than that of conventional SLP and MMSE-SLP.
This result illustrates the benefit of relaxing
the common-scaling requirement through user-specific scaling.

\begin{figure}[!t]
\centering
\includegraphics[width=3.6in]{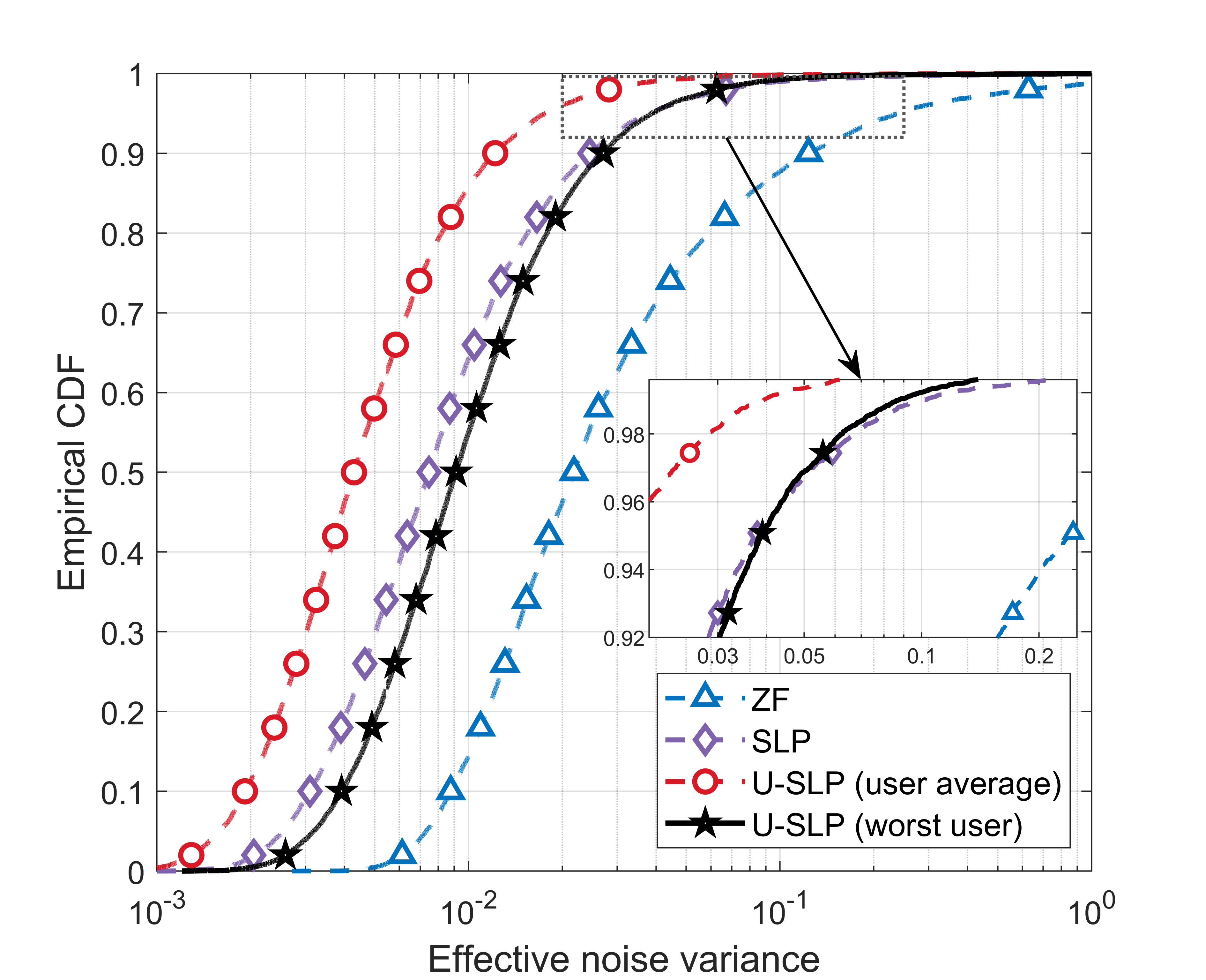}
\caption{Empirical CDF of the effective noise variance, 16QAM, SNR $=30$~dB, $N_t=K=12$.}
\label{cdf}
\end{figure}

Fig.~\ref{cdf} depicts the 
empirical cumulative distribution function (CDF) of the effective noise variance for 
16QAM with SNR $=30$~dB and $N_t=K=12$. 
The CDF of the user-average effective noise
variance of U-SLP lies to the left of those
of ZF and conventional SLP, indicating lower
average noise amplification. 
The worst-user CDF of U-SLP remains close to
that of conventional SLP and lies substantially
to the left of the ZF curve over most of the
displayed range.
Moreover, as magnified in the inset, 
the worst-user CDF of U-SLP crosses above 
conventional SLP around $\text{CDF} \approx 0.95$ and maintains 
a clear advantage throughout the ill-conditioned upper 
tail that dominates BER. 
This demonstrates that user-specific
scaling mitigates the severe noise amplification of conventional SLP in ill-conditioned channels, 
improving not only the user-average performance but also 
the worst-user robustness in error-prone realizations.

\begin{figure}[!t]
    \centering
    \begin{minipage}{0.88\columnwidth} 
        \centering
        \subfloat[SLP]{%
            \includegraphics[width=0.32\linewidth]{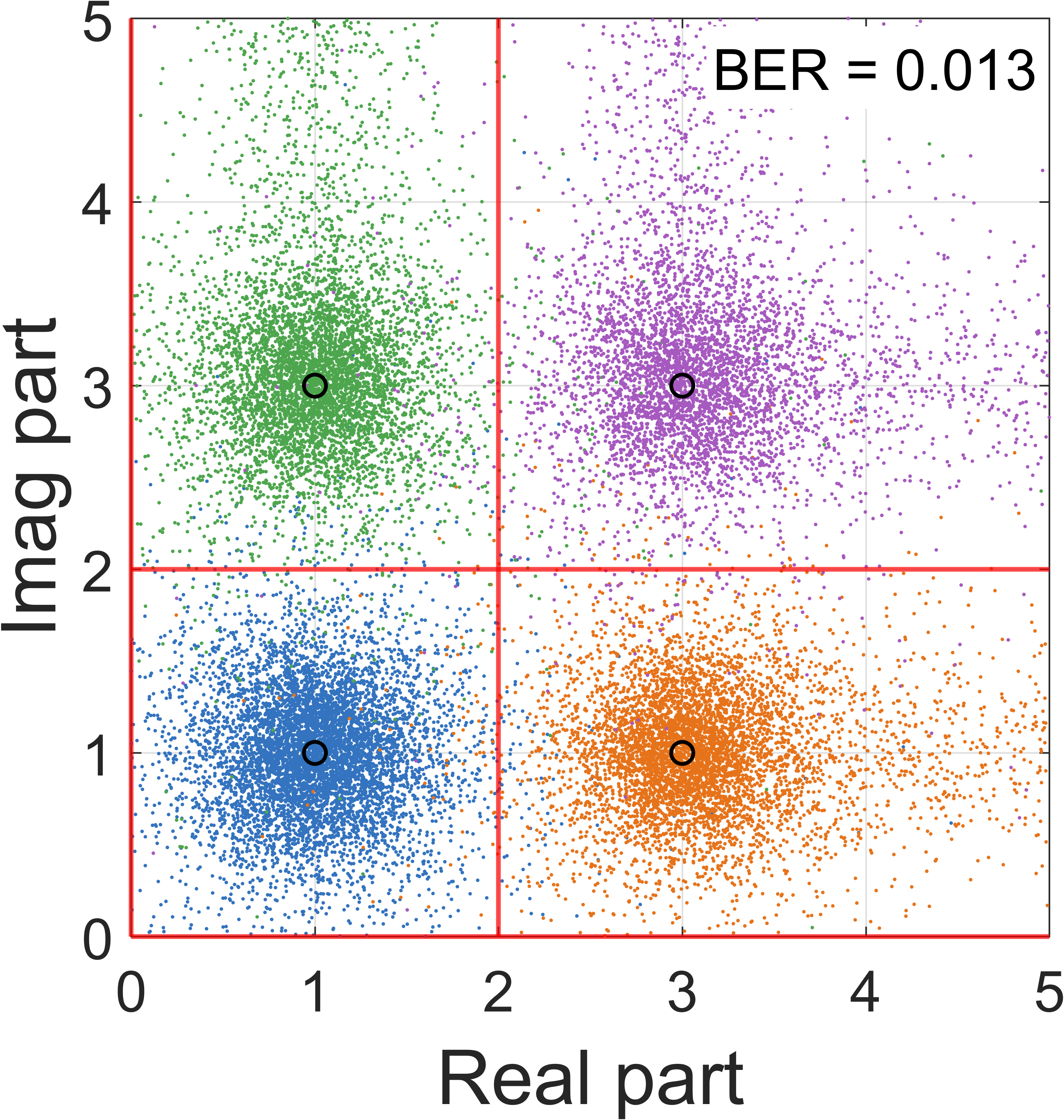}%
            \label{con1}%
        }\hfill
        \subfloat[MMSE-SLP]{%
            \includegraphics[width=0.32\linewidth]{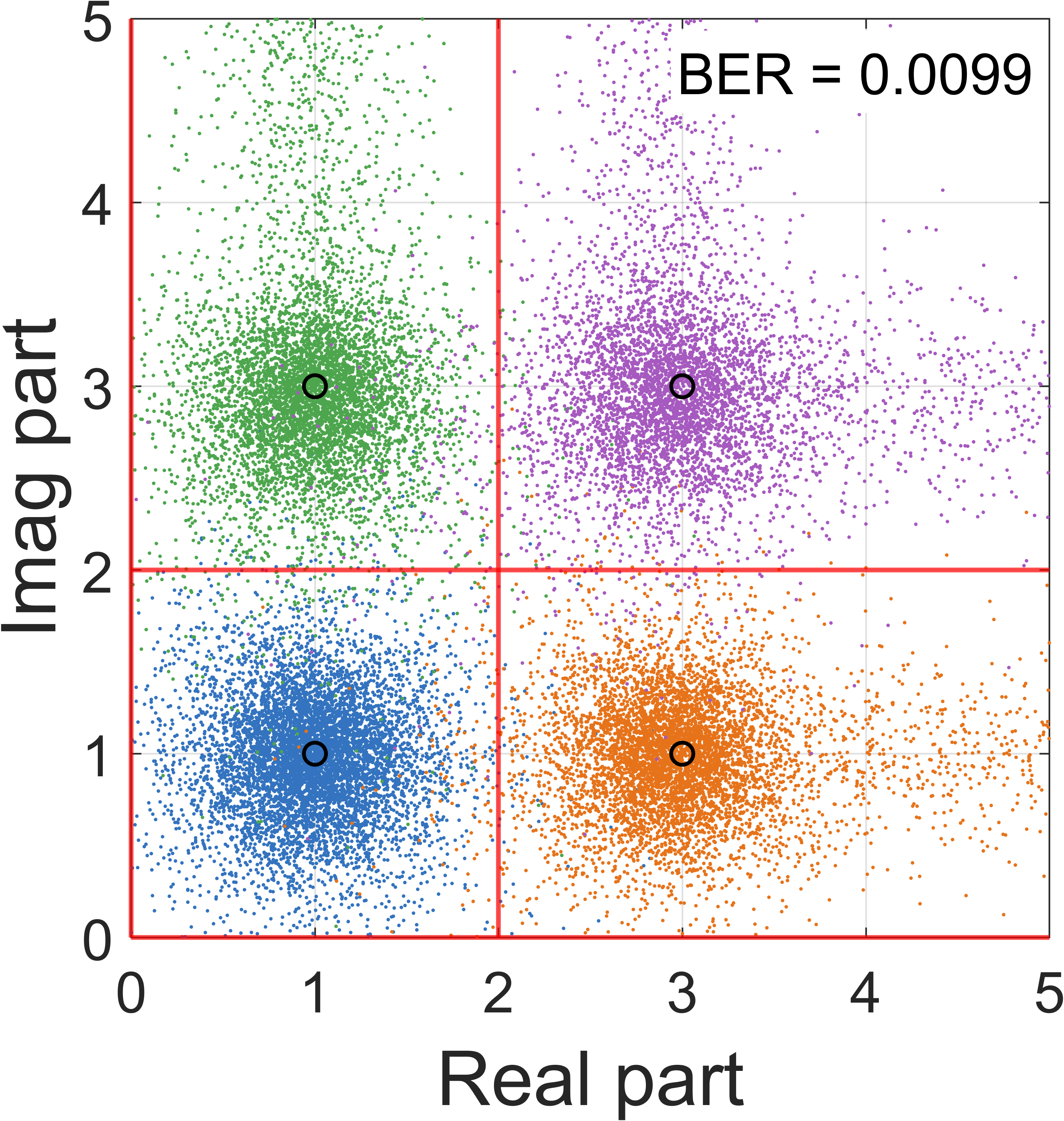}%
            \label{con2}%
        }\hfill
        \subfloat[U-SLP]{%
            \includegraphics[width=0.32\linewidth]{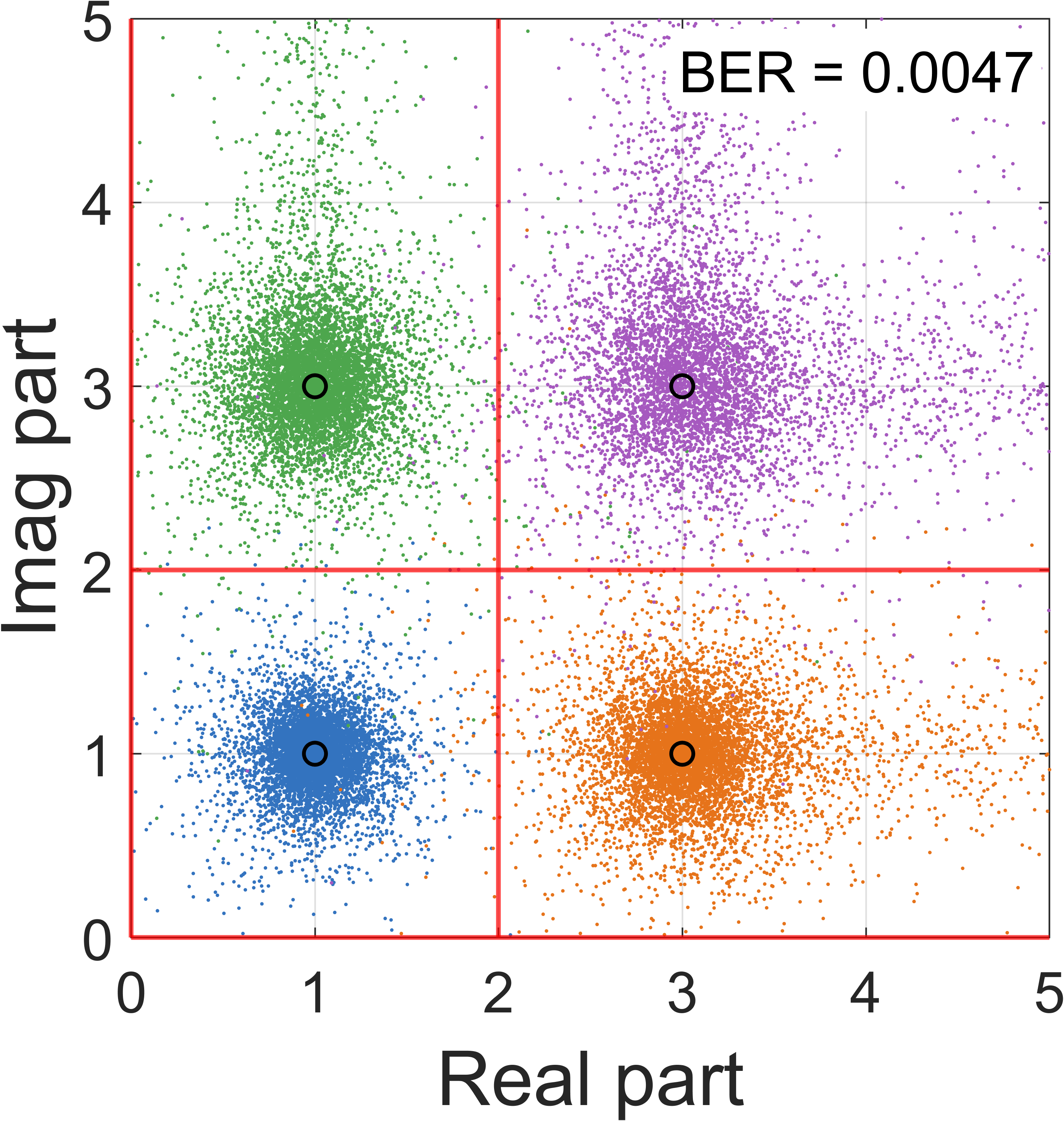}%
            \label{con3}%
        }
    \end{minipage}
    \caption{Rescaled received signals in the first quadrant, 16QAM, SNR $=25$~dB, $N_t=K=12$.}
    \label{con}
\end{figure}

Fig.~\ref{con} presents the final received signals
after receiver scaling for three SLP schemes, using a 16QAM constellation with $N_t=K=12$,
and an SNR of $25$~dB.
The red lines indicate the decision boundaries, while the blue, orange, yellow, 
and purple points represent the received signals corresponding to 
constellation points A, B, C, and D in Fig.~\ref{CI}, respectively.
Compared with SLP in Fig.~\ref{con1} and MMSE-SLP in Fig.~\ref{con2}, the received signals 
of U-SLP in Fig.~\ref{con3} are more tightly 
clustered around the original constellation points, particularly 
the inner constellation point A. This is because U-SLP employs user-specific scaling factors, 
thereby substantially reducing noise amplification.

\begin{figure}[!t]
\centering
\includegraphics[width=3.6in]{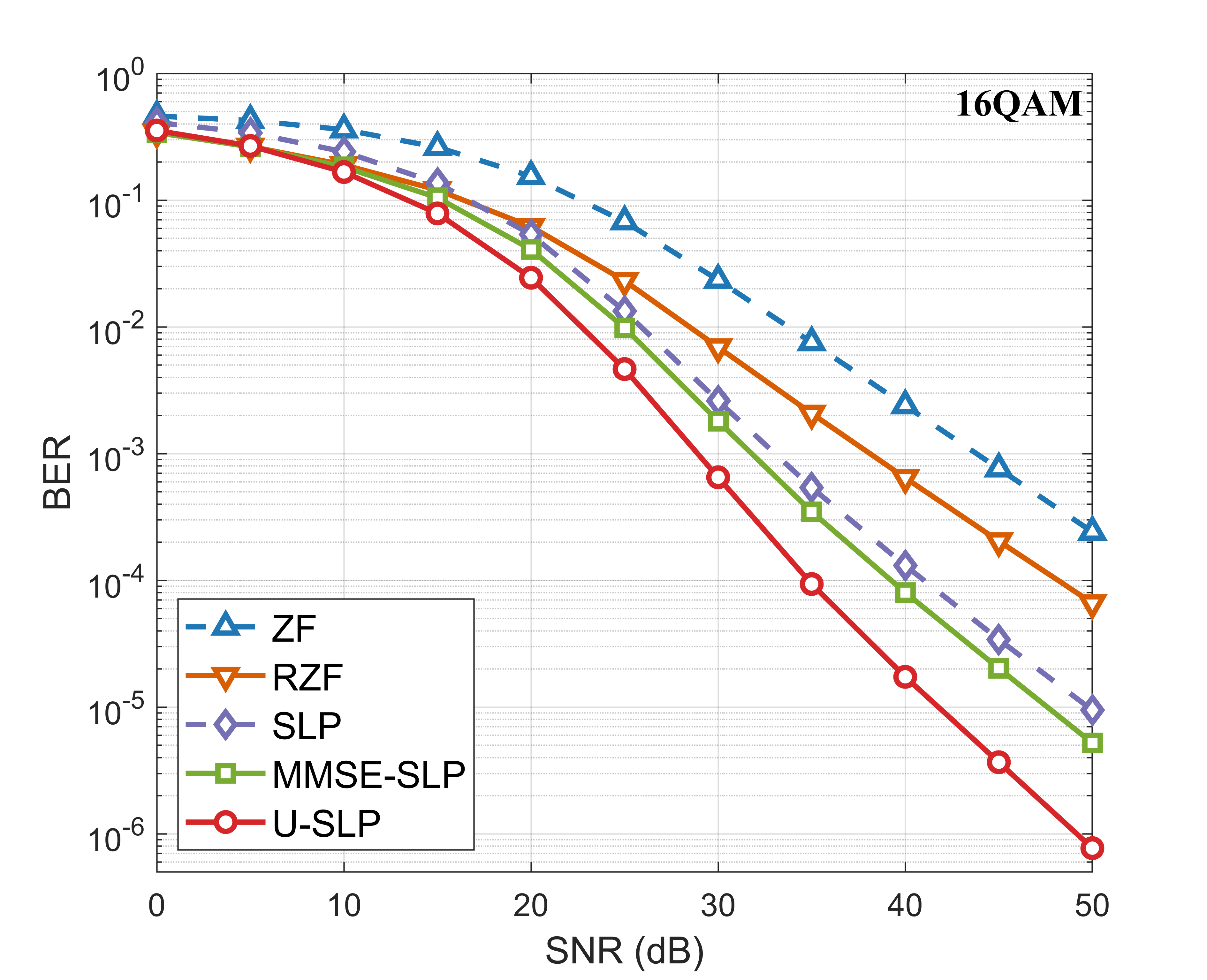}
\caption{BER v.s. SNR, 16QAM, $N_t=K=12$.}
\label{16QAM12}
\end{figure}

Fig.~\ref{16QAM12} compares the BER performance
of different precoding schemes for 16QAM with $N_t=K=12$.
Both conventional SLP and MMSE-SLP outperform ZF and RZF precoding,
illustrating the benefit of exploiting CI.
MMSE-SLP further improves upon conventional SLP
by relaxing the strict constellation constraints
to obtain a larger receiver scaling factor,
thereby reducing effective noise variance as depicted in Fig.~\ref{N}.
Notably, the proposed U-SLP achieves the lowest BER among
the compared schemes particularly in the high SNR regime.
By employing user-specific scaling factors,
U-SLP gains additional flexibility to reduce
the average effective noise variance while
preserving the CI conditions.
At high SNRs, the proposed U-SLP scheme achieves
SNR gains of approximately $18$~dB over ZF precoding, 
$13$~dB over RZF precoding and $8$~dB over both SLP and MMSE-SLP.
These results demonstrate the advantages of user-specific scaling in U-SLP compared 
with the common scaling in 
conventional SLP.

\begin{figure}[!t]
\centering
\includegraphics[width=3.6in]{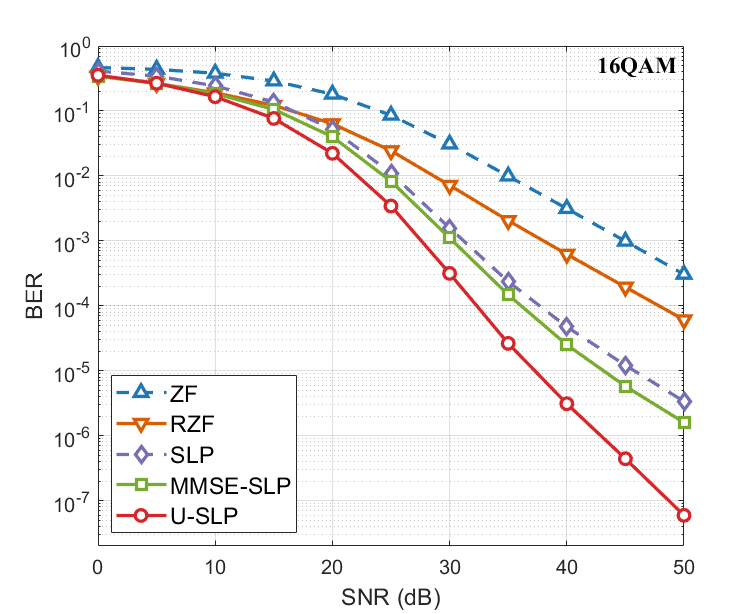}
\caption{BER v.s. SNR, 16QAM, $N_t=K=16$.}
\label{16QAM16}
\end{figure}

Fig.~\ref{16QAM16} presents the corresponding
BER performance when the number of antennas is increased
to $N_t=K=16$ in 16QAM.
As the number of users and antennas increases,
the BER of ZF and RZF increases slightly,
whereas the SLP, MMSE-SLP and U-SLP schemes achieve lower
BERs compared with Fig.~\ref{16QAM12}.
This is because as the number of antennas increases, 
more CI can be utilized.
The proposed U-SLP scheme achieves the
best performance and significantly outperforms the other four precoding
methods in the high SNR regime, achieving
SNR gains of approximately $9$~dB over both SLP and MMSE-SLP.

\begin{figure}[!t]
\centering
\includegraphics[width=3.6in]{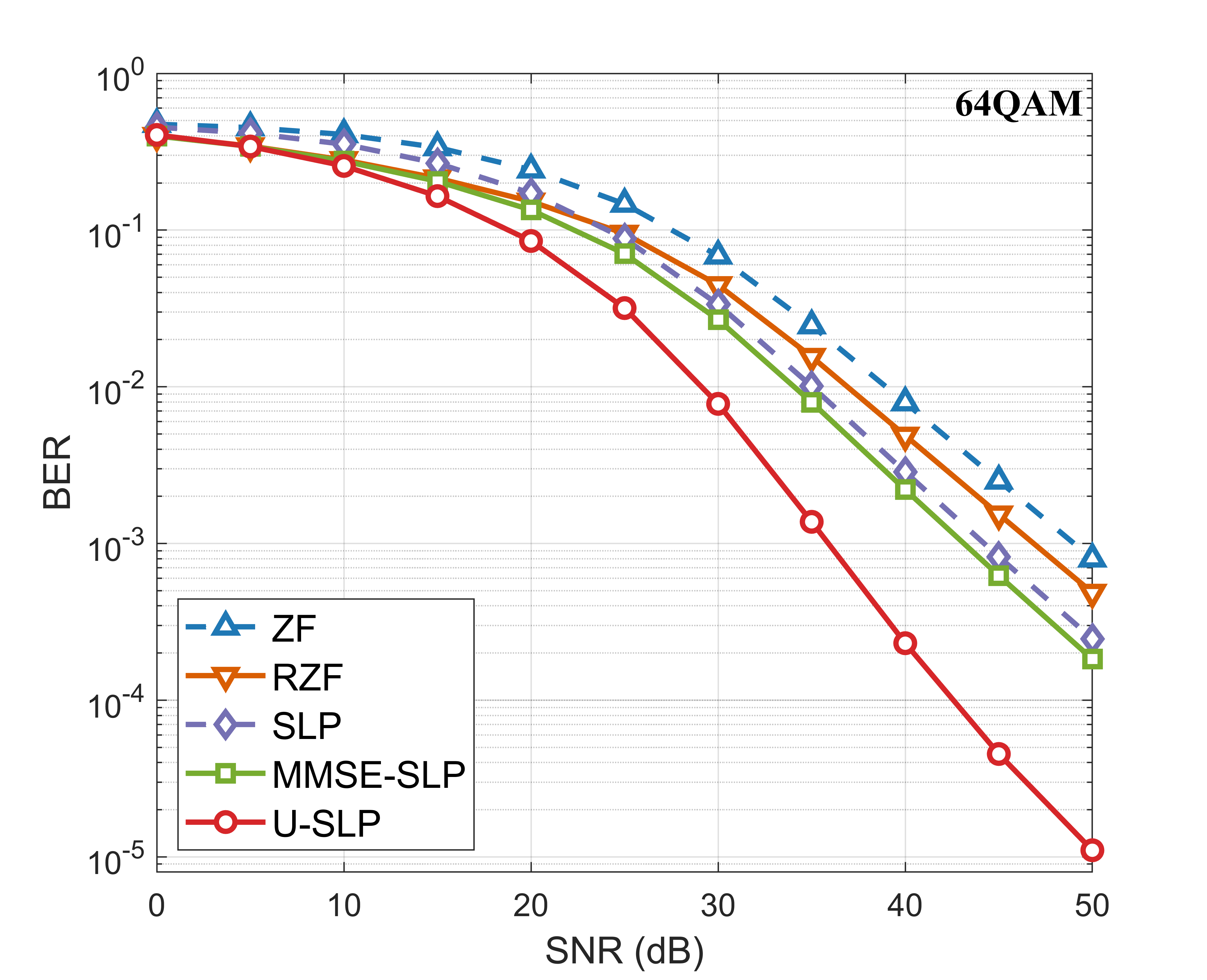}
\caption{BER v.s. SNR, 64QAM, $N_t=K=12$.}
\label{64QAM12}
\end{figure}

Fig.~\ref{64QAM12} compares the BER performance
of different precoding schemes when 64QAM is employed with $N_t=K=12$.
Compared with the 16QAM results in Fig.~\ref{16QAM12}, 
it can be observed that the performance advantages
of conventional SLP and MMSE-SLP over ZF and RZF
are considerably reduced.
This trend can be attributed to the smaller
fraction of outer constellation points
that can exploit CI as the
modulation order increases.
Nevertheless, the proposed U-SLP maintains
a substantial BER advantage over all benchmarks.
Its user-specific scaling factors provide
additional design freedom, allowing
the average effective noise variance to be 
reduced even when conventional
CI exploitation becomes more limited.
At high SNRs, the proposed U-SLP scheme still achieves
SNR gains of approximately $15$~dB over ZF precoding
and $10$~dB over SLP.
These results highlight the benefits of
user-specific scaling for higher-order QAM.

\begin{figure}[!t]
\centering
\includegraphics[width=3.6in]{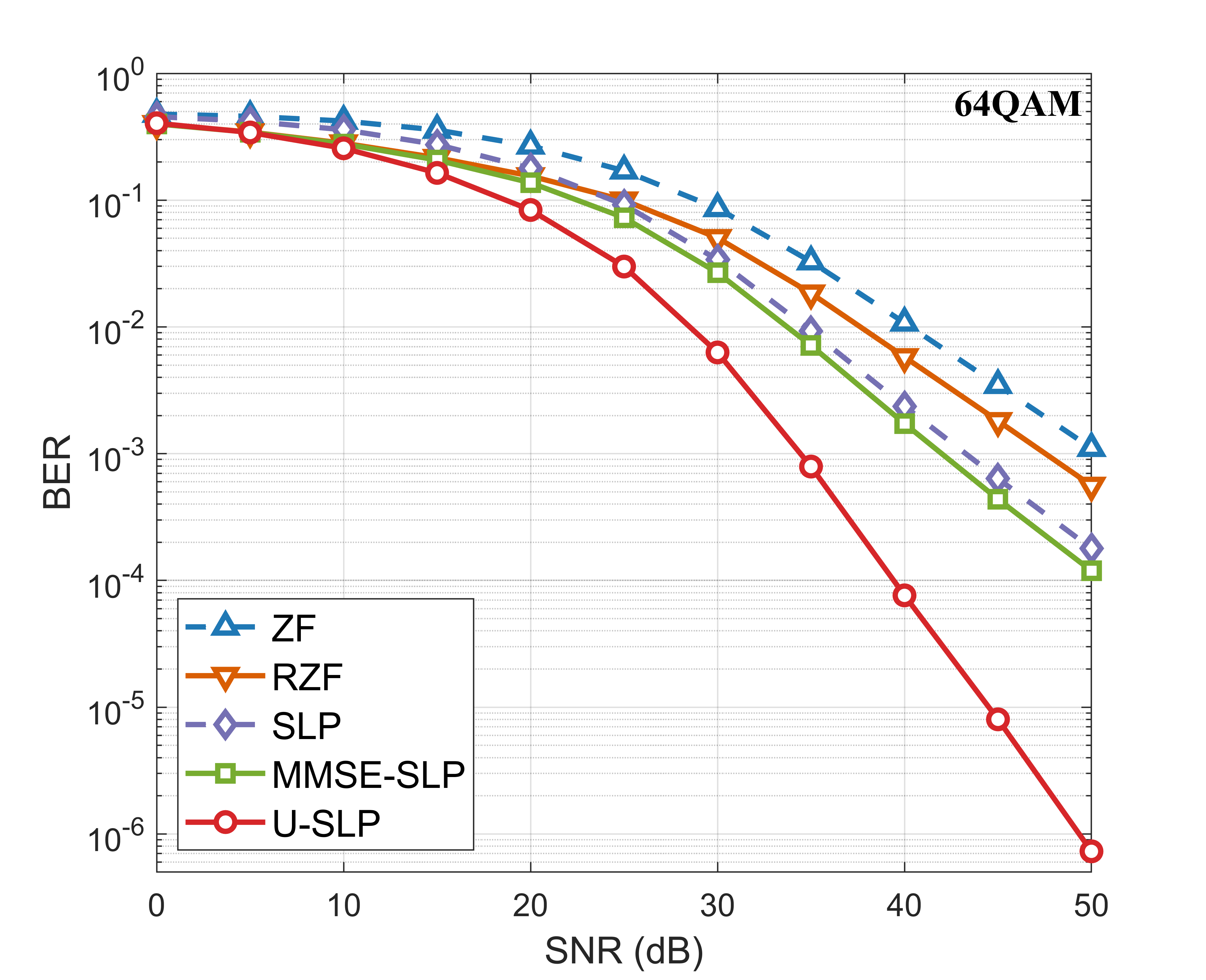}
\caption{BER v.s. SNR, 64QAM, $N_t=K=16$.}
\label{64QAM16}
\end{figure}

Fig.~\ref{64QAM16} presents the BER performance
for 64QAM with
$N_t=K=16$.
Compared with Fig.~\ref{64QAM12}, ZF and RZF
exhibit slightly higher BERs, whereas the three
SLP schemes benefit from the additional
CI exploitation when the number of antennas increases.
The proposed U-SLP achieves the lowest BER,
and its advantage over conventional SLP and
MMSE-SLP becomes more pronounced in the
high SNR regime.
In the high SNR regime, U-SLP achieves approximate
SNR gains of $15$~dB and $12$~dB over RZF and
conventional SLP, respectively.
Moreover, at an SNR of $50$~dB, U-SLP achieves
a BER below $10^{-6}$, while the BERs of
conventional SLP and MMSE-SLP remain above
$10^{-4}$.
These results further demonstrate the benefits
of user-specific scaling in higher-order QAM with more antennas.

\begin{figure}[!t]
\centering
\includegraphics[width=3.6in]{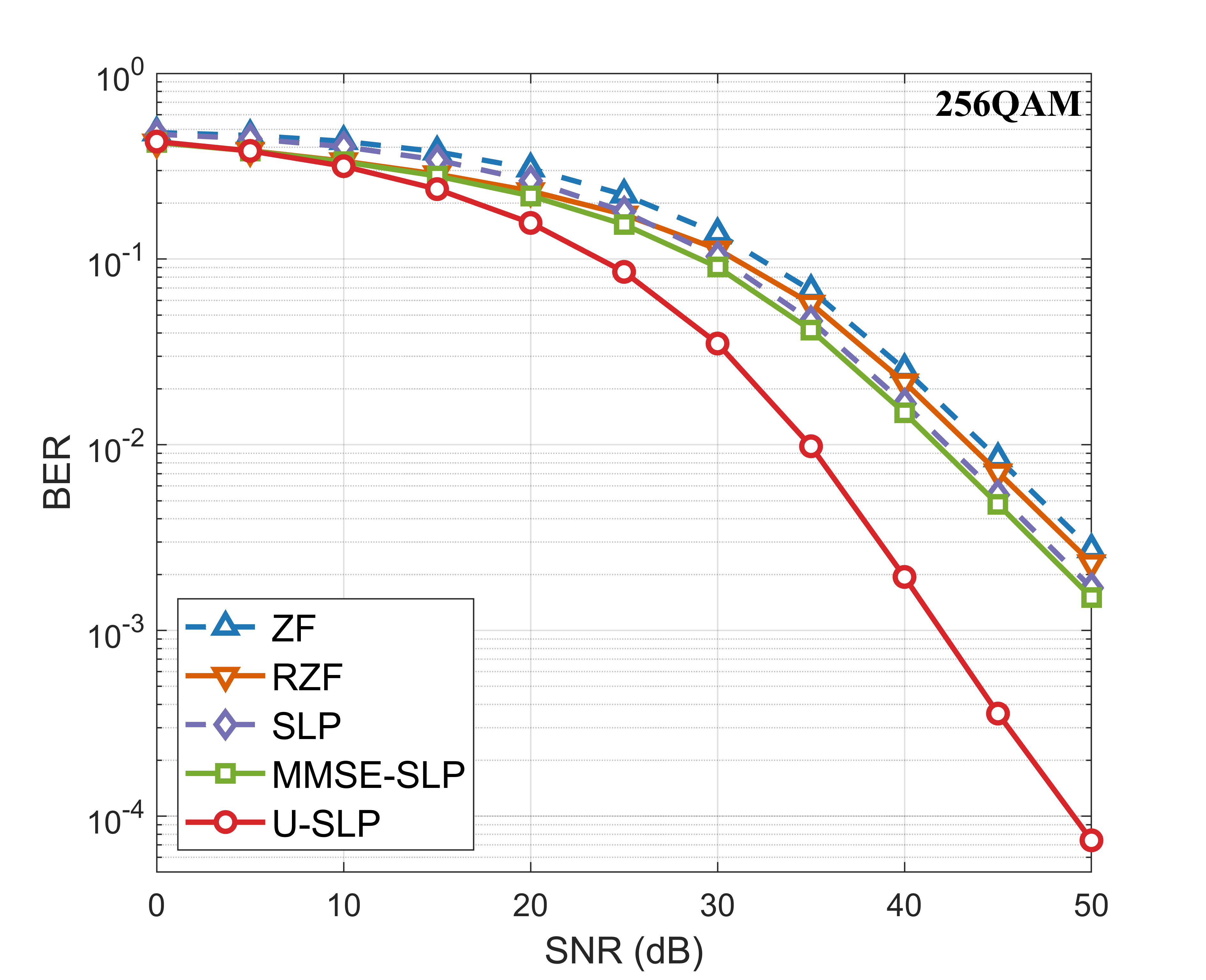}
\caption{BER v.s. SNR, 256QAM, $N_t=K=12$.}
\label{256QAM12}
\end{figure}

\begin{figure}[!t]
\centering
\includegraphics[width=3.6in]{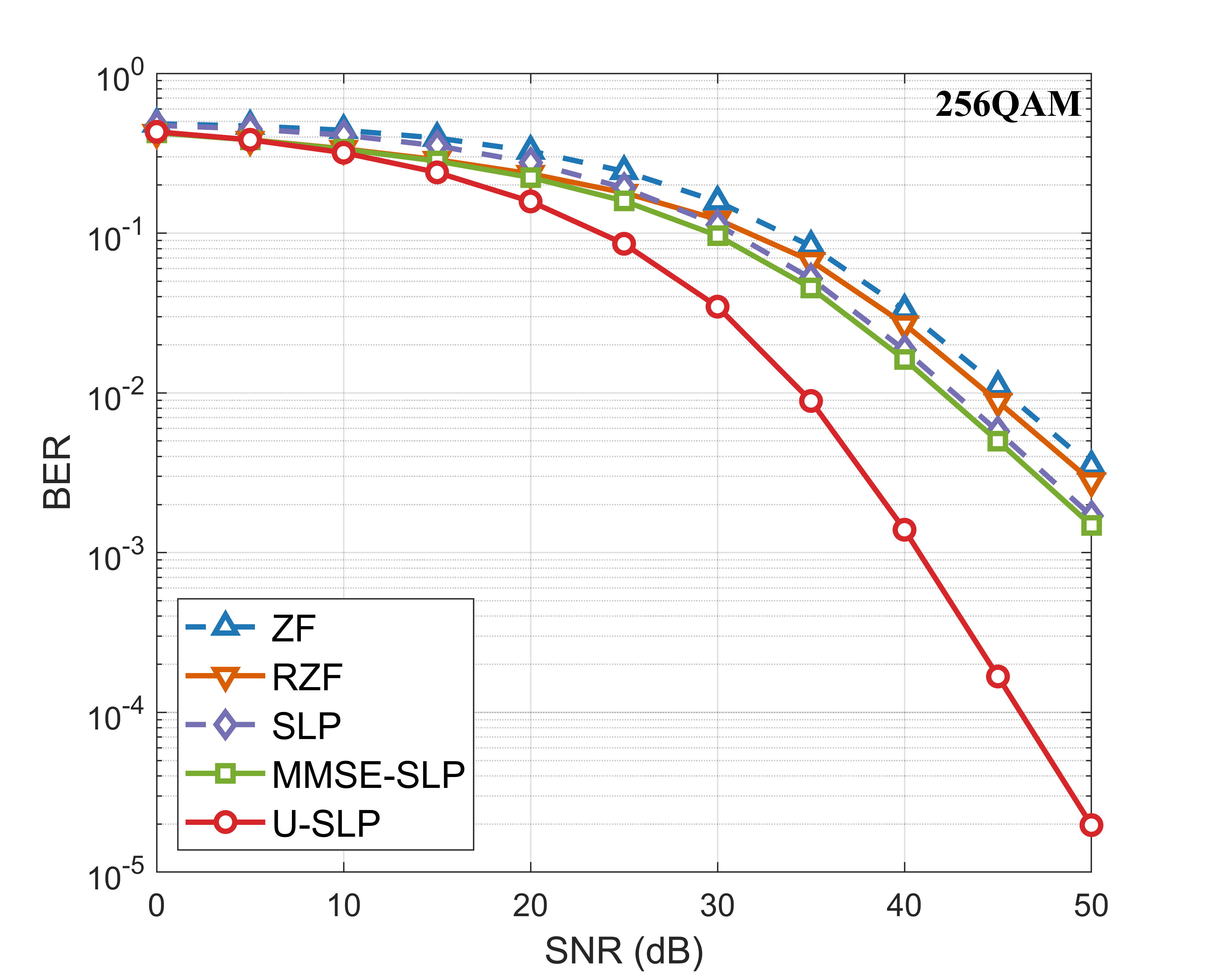}
\caption{BER v.s. SNR, 256QAM, $N_t=K=16$.}
\label{256QAM16}
\end{figure}

Fig.~\ref{256QAM12} and Fig.~\ref{256QAM16} compare the BER performance of different precoding 
methods for 256QAM with 
$N_t=K=12$ and $N_t=K=16$, respectively.
As the modulation order increases, the performance gains of 
conventional SLP and MMSE-SLP over ZF and RZF become more negligible.
For higher-order QAM, only a smaller fraction of outer constellation points 
can exploit CI, and the performance of conventional SLP is 
increasingly constrained by the large proportion of inner constellation points.
In comparison, the proposed U-SLP assigns a 
user-specific scaling factor to each user to better exploit the available 
system degrees of freedom, thereby substantially improving BER performance.
At high SNRs with $N_t=K=12$ in Fig.~\ref{256QAM12}, U-SLP achieves approximate
SNR gains of $11$~dB and $9$~dB over ZF and
conventional SLP, respectively.
At an SNR of $50$~dB with $N_t=K=16$ in Fig.~\ref{256QAM16}, U-SLP achieves 
a BER of approximately $10^{-5}$, whereas the BERs of linear 
precoding and conventional SLP schemes remain above $10^{-3}$.

\begin{figure}[!t]
\centering
\includegraphics[width=3.6in]{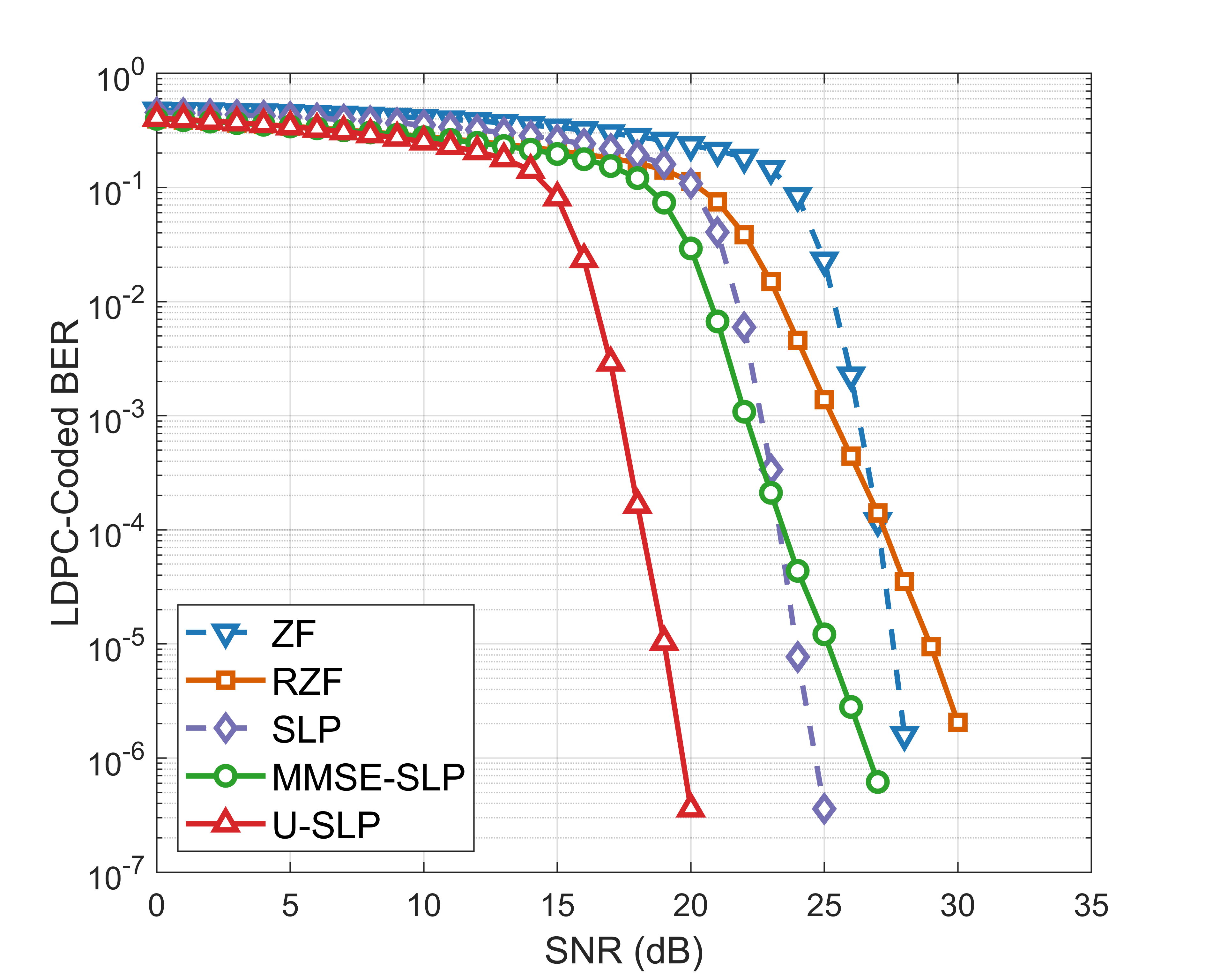}
\caption{LDPC-Coded BER v.s. SNR, 64QAM, $N_t=K=12$, codeword length $=648$ and code rate $=0.5$.}
\label{coded}
\end{figure}

Fig.~\ref{coded} evaluates the coded BER performance using
a low-density parity-check (LDPC) code with a codeword
length of $648$ bits and a code rate of $0.5$. 
Soft-input decoding employs the
sum-product algorithm with a maximum of $40$ iterations
and early termination when all parity-check equations
are satisfied. The input log-likelihood ratios (LLRs)
are calculated using the max-log approximation based
on the standard QAM constellation and the effective
noise variance after receive scaling and gain
normalization, and are clipped to $[-50,50]$.
The proposed U-SLP enters the waterfall region at the lowest SNR
and achieves a BER below $10^{-5}$ at approximately $19$~dB. MMSE-SLP
and conventional SLP follow, while RZF and ZF require higher
SNRs to reach comparable BER. For example, U-SLP reaches the
$10^{-5}$ BER level roughly $5$~dB earlier than SLP and about $9$~dB
earlier than ZF. These results demonstrate
that the performance advantage of the proposed
user-specific scaling design
is retained with LDPC coding.

\section{Conclusion}
\label{sec:conclusion}

This paper proposes a U-SLP
framework for QAM-modulated MU-MISO downlink systems.
By replacing the common scaling factor with
user-specific scaling factors, the proposed
scheme improves the overall error-rate performance by
minimizing the average effective noise variance
while preserving the CI conditions.
Through the KKT conditions of the power minimization
subproblem, we eliminate the precoding matrix
and obtain a reduced product minimization
problem.
Exploiting its scaling invariance, we further establish
an exact convex reformulation and prove the
existence and uniqueness of its global minimizer.
A direct BCD algorithm with Newton updates is
then developed to solve the reformulated problem.
Simulation results demonstrate that the proposed
U-SLP achieves improved BER performance over linear precoding and conventional SLP methods, with
particularly pronounced benefits for higher-order
QAM modulations.
These results highlight the effectiveness of
user-specific scaling in extending the design
flexibility of conventional SLP.

\appendices

\section{Proof of Proposition~\ref{prop:precoding_structure}}
\label{app:precoding_structure}

For a given target vector $\mathbf{z} = \diag(\mathbf{t})\mathbf{s} + \tilde{\mathbf{u}}$, 
introduce the complex Lagrange multiplier vector $\bm{\updelta} \in \C^{K \times 1}$ for 
the equality constraint in \eqref{eq:P1_C1}. The real-valued Lagrangian of $\mathcal{P}_2$ is
\begin{equation}
\mathcal{L}_2(\tilde{\mathbf{P}}, \bm{\updelta}) = \norm{\tilde{\mathbf{P}}\mathbf{s}}_2^2 + \Real\!\left\{\bm{\updelta}^H\left(\mathbf{H}\tilde{\mathbf{P}}\mathbf{s} - \mathbf{z}\right)\right\}.
\label{eq:app_L1}
\end{equation}
Setting the complex gradient of $\mathcal{L}_2$ with respect to $\tilde{\mathbf{P}}^*$ to zero yields the KKT conditions
\begin{subequations}
\label{eq:app_KKT_P1}
\begin{align}
2\tilde{\mathbf P}\mathbf s\mathbf s^H
+\mathbf H^H\bm{\updelta}\mathbf s^H
&=\zero,
\label{eq:app_P2_stationarity}\\
\mathbf H\tilde{\mathbf P}\mathbf s-\mathbf z
&=\zero.
\label{eq:app_P2_feasibility}
\end{align}
\end{subequations}
Since $\mathcal P_2$ contains only an equality constraint,
$\bm{\updelta}$ is unrestricted, and no complementary
slackness condition is needed.

Define the unscaled transmit vector as
$\mathbf x_0=\tilde{\mathbf P}\mathbf s$.
Right-multiplying \eqref{eq:app_P2_stationarity} by
$\mathbf s/(\mathbf s^H\mathbf s)$ gives
\begin{equation}
2\tilde{\mathbf P}\mathbf s+\mathbf H^H\bm{\updelta}
=\zero,
\end{equation}
and hence
\begin{equation}
\mathbf x_0
=-\frac12\mathbf H^H\bm{\updelta}.
\label{eq:app_x0_delta}
\end{equation}
Substituting \eqref{eq:app_x0_delta} into the feasibility
condition \eqref{eq:app_P2_feasibility} yields
\begin{equation}
-\frac12\mathbf H\mathbf H^H\bm{\updelta}
=\mathbf z.
\end{equation}
With
$\mathbf Q=(\mathbf H\mathbf H^H)^{-1}$,
the multiplier is therefore
\begin{equation}
\bm{\updelta}=-2\mathbf Q\mathbf z.
\label{eq:app_delta_closed}
\end{equation}
Combining \eqref{eq:app_x0_delta} and
\eqref{eq:app_delta_closed}, we obtain
\begin{equation}
\mathbf x_0=\mathbf H^H\mathbf Q\mathbf z.
\label{eq:app_x0_closed}
\end{equation}

The corresponding minimum-Frobenius-norm precoding
matrix satisfying $\tilde{\mathbf P}\mathbf s=\mathbf x_0$
is
\begin{equation}
\tilde{\mathbf P}
=
\frac{\mathbf x_0\mathbf s^H}{\mathbf s^H\mathbf s}
=
\frac{\mathbf H^H\mathbf Q\mathbf z\mathbf s^H}
{\mathbf s^H\mathbf s}.
\label{eq:app_P_closed}
\end{equation}

Substituting the resulting transmit vector into the objective
gives $E(\mathbf z)=\mathbf z^H\mathbf Q\mathbf z$, from which
the real-valued quadratic representation in
\eqref{eq:E_wMw} follows.

\section{Proof of Proposition~\ref{prop:P4_convexity}}
\label{pro2}

To establish the convexity of $\mathcal P_5$, we first show
that $\mathbf M$ is positive semidefinite.
For any nonzero real vector
$\mathbf a=[\mathbf a_{\mathrm R}^T,
\mathbf a_{\mathrm I}^T]^T$, let
$\mathbf a_{\mathrm c}
=\mathbf a_{\mathrm R}+j\mathbf a_{\mathrm I}$.
The real representation of $\mathbf Q$ satisfies
\begin{equation}
\mathbf a^T\mathbf Q_{\mathrm E}\mathbf a
=
\mathbf a_{\mathrm c}^H\mathbf Q\mathbf a_{\mathrm c}
>0.
\label{eq:app_QR_pd}
\end{equation}
Thus, $\mathbf Q_{\mathrm E}\succ\mathbf0$.
Using
$\mathbf M=\mathbf B^T\mathbf Q_{\mathrm E}\mathbf B$, for every real vector $\mathbf d$
we obtain
\begin{equation}
\mathbf d^T\mathbf M\mathbf d
=
(\mathbf B\mathbf d)^T
\mathbf Q_{\mathrm E}(\mathbf B\mathbf d)
\ge0.
\label{eq:app_M_psd}
\end{equation}
Therefore, $\mathbf M\succeq\mathbf0$. The Hessian of $G$ is
\begin{equation}
\nabla^2G(\tilde{\mathbf w})
=
2\mathbf M+
\begin{bmatrix}
\displaystyle
\frac{6}{K}\operatorname{diag}
(\tilde t_1^{-4},\ldots,\tilde t_K^{-4})
&
\mathbf0\\
\mathbf0&\mathbf0
\end{bmatrix}.
\label{eq:app_G_hessian}
\end{equation}
For any nonzero direction
$\mathbf d=[\mathbf d_t^T,\mathbf d_v^T]^T$,
its quadratic form is
\begin{equation}
\mathbf d^T\nabla^2G(\tilde{\mathbf w})\mathbf d
=
2(\mathbf B\mathbf d)^T
\mathbf Q_{\mathrm E}(\mathbf B\mathbf d)
+
\frac{6}{K}\sum_{k=1}^{K}
\tilde t_k^{-4}[\mathbf d_t]_k^2.
\label{eq:app_G_directional_curvature}
\end{equation}
If $\mathbf d_t\ne\mathbf0$, the second term is
strictly positive.
If $\mathbf d_t=\mathbf0$, then
$\mathbf d_v\ne\mathbf0$ and
$\mathbf B\mathbf d=\mathbf E_{\mathcal O}\mathbf d_v$.
The columns of $\mathbf E_{\mathcal O}$ are signed
distinct canonical basis vectors, so
$\mathbf E_{\mathcal O}$ has full column rank.
Consequently,
$\mathbf E_{\mathcal O}\mathbf d_v\ne\mathbf0$,
and the first term in
\eqref{eq:app_G_directional_curvature} is strictly
positive because $\mathbf Q_{\mathrm E}\succ\mathbf0$.
When $n_{\mathcal O}=0$, only the first case is needed.
It follows that
$\nabla^2G(\tilde{\mathbf w})\succ\mathbf0$
throughout $\mathcal C$.
Hence, $G$ is strictly convex on the convex feasible
set $\mathcal C$.

We next establish the existence of an optimal solution.
For any $\tilde{\mathbf w}\in\mathcal C$,
the outer perturbations have the same signs as
the corresponding symbol components. Hence,
\begin{equation}
(\mathbf S_{\mathrm{mat}}\tilde{\mathbf t})^T
\mathbf E_{\mathcal O}\tilde{\mathbf v}_{\mathcal O}
\ge0.
\label{eq:app_nonnegative_cross_term}
\end{equation}
Moreover, the column structure of the two matrices satisfies
\begin{align}
\|\mathbf S_{\mathrm{mat}}\tilde{\mathbf t}\|_2^2
&=
\sum_{k=1}^{K}|s_k|^2\tilde t_k^2,
\\
\|\mathbf E_{\mathcal O}\tilde{\mathbf v}_{\mathcal O}\|_2^2
&=
\|\tilde{\mathbf v}_{\mathcal O}\|_2^2.
\end{align}
When $n_{\mathcal O}=0$, terms involving
$\tilde{\mathbf v}_{\mathcal O}$ are absent.
Based on this observation, expanding $\|\mathbf B\tilde{\mathbf w}\|_2^2$ yields
\begin{align}
\|\mathbf B\tilde{\mathbf w}\|_2^2
&=
\|\mathbf S_{\mathrm{mat}}\tilde{\mathbf t}\|_2^2
+
\|\mathbf E_{\mathcal O}
\tilde{\mathbf v}_{\mathcal O}\|_2^2
\nonumber
+
2(\mathbf S_{\mathrm{mat}}\tilde{\mathbf t})^T
\mathbf E_{\mathcal O}\tilde{\mathbf v}_{\mathcal O}
\nonumber\\
&\ge
\sum_{k=1}^{K}|s_k|^2\tilde t_k^2
+
\|\tilde{\mathbf v}_{\mathcal O}\|_2^2
\nonumber\\
&\ge
c_s\|\tilde{\mathbf w}\|_2^2,
\label{eq:app_cone_norm_bound}
\end{align}
where
\[
c_s
=
\min\left\{1,\min_{1\le k\le K}|s_k|^2\right\}>0.
\]
The strict positivity of $c_s$ follows from the nonzero modulated
symbols of the QAM constellation considered herein.
Consequently,
\begin{align}
\tilde{\mathbf w}^T\mathbf M\tilde{\mathbf w}
&=
(\mathbf B\tilde{\mathbf w})^T
\mathbf Q_{\mathrm E}(\mathbf B\tilde{\mathbf w})
\nonumber\\
&\ge
\lambda_{\min}(\mathbf Q_{\mathrm E})
\|\mathbf B\tilde{\mathbf w}\|_2^2
\nonumber\\
&\ge
c_E\|\tilde{\mathbf w}\|_2^2,
\label{eq:app_energy_lower_bound}
\end{align}
with
$c_E=\lambda_{\min}(\mathbf Q_{\mathrm E})c_s>0$.
This bound holds on the feasible cone $\mathcal C$
even when $\mathbf M$ is singular.

For any finite $\gamma>0$, every point in the
sublevel set $\mathcal L_\gamma
=
\{\tilde{\mathbf w}\in\mathcal C:
G(\tilde{\mathbf w})\le\gamma\}$
satisfies
\begin{equation}
\|\tilde{\mathbf w}\|_2^2
\le\frac{\gamma}{c_E},
\qquad
\tilde t_k\ge\frac{1}{\sqrt{K\gamma}},
\quad k=1,\ldots,K.
\label{eq:app_sublevel_bounds}
\end{equation}
Thus, each nonempty sublevel set is bounded and
closed, with all $\tilde t_k$ bounded away from zero.
A feasible point with finite objective value is
given by $\tilde{\mathbf t}=\one$ and
$\tilde{\mathbf v}_{\mathcal O}=\mathbf0$.
Continuity of $G$ on the resulting compact sublevel
set ensures that its minimum is attained.
Together with strict convexity, this proves that
$\mathcal P_5$ admits a unique global minimizer
$\tilde{\mathbf w}^\star$.

\section{Proof of Proposition~\ref{prop:P3_P4_equivalence}}
\label{app:equivalence}

To establish exact equivalence, define the normalized
feasible set of $\mathcal P_4$ as
\[
\mathcal S
=
\left\{
\mathbf w\in\mathcal C:
\frac{1}{K}\one^T\mathbf t=1
\right\}.
\]
Every $\tilde{\mathbf w}\in\mathcal C$ admits
the unique decomposition
\begin{equation}
\tilde{\mathbf w}=\beta\mathbf w,
\qquad
\beta=\frac{1}{K}\one^T\tilde{\mathbf t}>0,
\qquad
\mathbf w\in\mathcal S.
\label{eq:ray_decomposition}
\end{equation}
For any fixed $\mathbf w\in\mathcal S$,
homogeneity gives
\begin{equation}
G(\beta\mathbf w)
=
\beta^2\mathbf w^T\mathbf M\mathbf w
+
\beta^{-2}\Phi(\mathbf t).
\label{eq:G_beta}
\end{equation}
By \eqref{eq:app_energy_lower_bound},
$\mathbf w^T\mathbf M\mathbf w>0$ for
$\mathbf w\in\mathcal S$, and
$\Phi(\mathbf t)>0$.
Differentiating with respect to $\beta$ yields
\begin{align}
\frac{\mathrm dG(\beta\mathbf w)}{\mathrm d\beta}
&=
2\beta\mathbf w^T\mathbf M\mathbf w
-
2\beta^{-3}\Phi(\mathbf t),
\\
\frac{\mathrm d^2G(\beta\mathbf w)}{\mathrm d\beta^2}
&=
2\mathbf w^T\mathbf M\mathbf w
+
6\beta^{-4}\Phi(\mathbf t)
>0.
\end{align}
Hence, the unique minimizing scale is
\begin{equation}
\beta^\star(\mathbf w)
=
\left(
\frac{\Phi(\mathbf t)}
{\mathbf w^T\mathbf M\mathbf w}
\right)^{1/4}.
\label{eq:optimal_scale_P4}
\end{equation}
Substituting this scale into
\eqref{eq:G_beta} gives
\begin{equation}
\min_{\beta>0}G(\beta\mathbf w)
=
2\sqrt{
(\mathbf w^T\mathbf M\mathbf w)\Phi(\mathbf t)
}
=
2\sqrt{J(\mathbf w)}.
\label{eq:ray_minimum}
\end{equation}

Normalize the unique global minimizer of
$\mathcal P_5$ as
\begin{equation}
b=\frac{1}{K}\one^T\tilde{\mathbf t}^\star,
\qquad
\mathbf w^\star=\frac{\tilde{\mathbf w}^\star}{b}
\in\mathcal S.
\label{eq:app_normalized_solution}
\end{equation}
Global optimality requires
$b=\beta^\star(\mathbf w^\star)$;
otherwise, optimizing the scale along the same ray
would strictly decrease $G$.
Therefore, for every $\mathbf w\in\mathcal S$,
\begin{align}
2\sqrt{J(\mathbf w^\star)}
&=
G(\tilde{\mathbf w}^\star)
\nonumber\\
&\le
G\bigl(\beta^\star(\mathbf w)\mathbf w\bigr)
=
2\sqrt{J(\mathbf w)}.
\label{eq:P4_to_P3}
\end{align}
Since the square-root function is strictly increasing,
$\mathbf w^\star$ is a global minimizer of
$\mathcal P_4$.

Conversely, let $\hat{\mathbf w}$ be any global
minimizer of $\mathcal P_4$, and define
\[
\hat{\tilde{\mathbf w}}
=
\beta^\star(\hat{\mathbf w})\hat{\mathbf w}.
\]
For any $\tilde{\mathbf w}\in\mathcal C$, write
$\tilde{\mathbf w}=\beta\mathbf w$ with
$\mathbf w\in\mathcal S$. Then
\begin{align}
G(\tilde{\mathbf w})
&\ge
\min_{\lambda>0}G(\lambda\mathbf w)
=
2\sqrt{J(\mathbf w)}
\nonumber\\
&\ge
2\sqrt{J(\hat{\mathbf w})}
=
G(\hat{\tilde{\mathbf w}}).
\label{eq:P3_to_P4}
\end{align}
Thus, $\hat{\tilde{\mathbf w}}$ is a global minimizer
of $\mathcal P_5$. By uniqueness,
$\hat{\tilde{\mathbf w}}=\tilde{\mathbf w}^\star$.
Normalizing both sides gives
$\hat{\mathbf w}=\mathbf w^\star$.
Hence, $\mathcal P_4$ also admits a unique global
minimizer, recovered through
\eqref{eq:w_star_from_P4}.

Finally, evaluating \eqref{eq:ray_minimum}
at $\mathbf w^\star$ establishes
\begin{equation}
G(\tilde{\mathbf w}^\star)
=
2\sqrt{J(\mathbf w^\star)}.
\end{equation}
This establishes the exact equivalence of the two problems.

\bibliographystyle{IEEEtran}
\bibliography{IEEEabrv,references}

\end{document}